\documentclass[
reprint,
a4paper,
twocolumn,
aps,
physrev,
floatfix,
longbibliography
]{revtex4-2}

\usepackage{amsmath,amssymb,amsfonts,amsthm}
\usepackage{dsfont}
\usepackage{mathtools}
\usepackage{bm}
\usepackage{physics}
\usepackage{graphicx}
\usepackage{xcolor}
\usepackage[english]{babel}
\usepackage{placeins}
\usepackage{tikz}
\usetikzlibrary{shapes.geometric}
\DeclareRobustCommand{\vsource}{\tikz[baseline=-0.6ex]\node[star,star points=5,star point ratio=2.2,fill=white,draw=black,line width=0.5pt,inner sep=0pt,minimum size=6pt]{};}

\graphicspath{{assets_v80/figures/}{assets_v79/figures/}{assets_v78/figures/}{assets_v70/figures/}{assets_v42/figures/}{assets_v41/figures/}{assets_v40/figures/}{assets_v39/figures/}{assets_v38/figures/}{assets_v37/figures/}{assets_v36/figures/}{assets_v35/figures/}{assets_v34/figures/}{assets_v32/figures/}{assets_v31/figures/}{assets_v29/figures/}{assets_v27/figures/}{assets_v24/figures/}{assets_v22/figures/}{assets_v21/figures/}{assets_v20/figures/}{assets_v19/figures/}{assets_v17/figures/}}

\usepackage[
colorlinks=true,
bookmarks=false,
linkcolor=blue,
citecolor=blue,
urlcolor=blue
]{hyperref}
\hypersetup{pdftitle={Circulation of attracting and repelling limit cycles in Liouvillian eigenoperators},pdfauthor={Kilian Seibold}}

\providecommand{\dissip}[1]{\mathcal{D}[#1]}
\newcommand{\SMsec}[1]{Sec.~\ref*{S-#1} of the SM}
\newcommand{\SMSec}[1]{Section~\ref*{S-#1} of the SM}
\newcommand{\SMfig}[1]{SM Fig.~\ref*{S-#1}}

\providecommand{\sgn}{\operatorname{sgn}}
\newcommand{\Ut}{\widetilde U}
\newcommand{\Ft}{\widetilde F}
\newcommand{\kt}{\tilde\kappa}

\newcommand{\affilUKON}{Department of Physics, University of Konstanz, 78457 Konstanz, Germany}

\begin{document}

\title{Circulation of attracting and repelling limit cycles in Liouvillian eigenoperators}

\author{Kilian Seibold}\affiliation{\affilUKON}

\begin{abstract}
In driven nonlinear resonators, multiple self-sustained oscillations can coexist, each an attracting limit cycle in the semiclassical limit.
A repelling limit cycle can decide which one an initial state reaches, yet for weak quantum fluctuations leaves little trace in the stationary state.
Attracting cycles are known to appear in right eigenoperators of slow Liouvillian modes, which set what each mode adds to the state.
From the Lindblad master equation, we show that repelling cycles appear in left eigenoperators of faster-decaying modes, which set how strongly an initial state excites each mode.
For weak fluctuations, we derive and confirm numerically that the slowest of these modes are excited most strongly near the cycle, where the probability of reaching a given oscillation varies most steeply.
For the mode of lowest nonzero frequency among them, the excitation phase winds once as the initial state circles the repelling cycle.
The winding times the sign of the frequency gives the direction of circulation in the drive frame.
When the repelling cycle reverses its circulation while the attracting cycles keep theirs, this product changes sign, whereas the stationary state varies smoothly.
Our results extend the spectral description of open quantum systems from attractors to the repelling orbits that select between them.
\end{abstract}

\maketitle

\begin{figure*}[t]
\centering
\includegraphics[width=\textwidth]{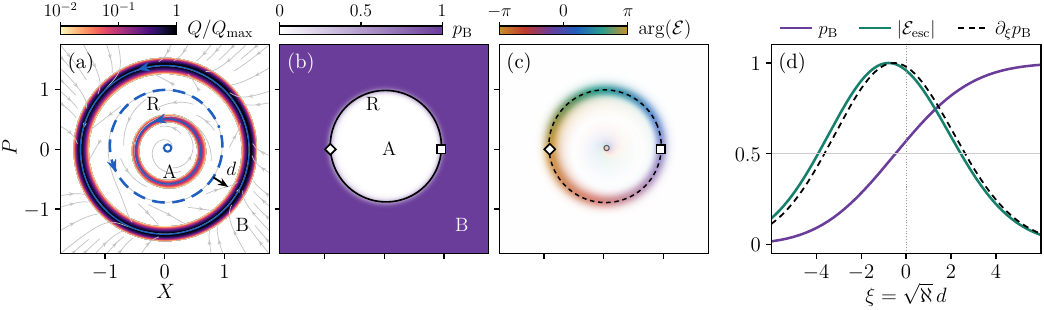}
\caption{\textit{Escape excitation concentrates where the settling probability changes fastest.}
Driven twin-cycle oscillator of Sec.~\ref{sec:liouvillian}, with frequency coefficient $b=2$ of Eq.~\eqref{eq:twinflow}, scaled drive $\Ft=0.05$ and occupation scale $\aleph=3200$.
(a) Mean-field flow over the stationary Husimi function $Q/Q_{\max}$ (log scale; white below $10^{-2}$). Solid and dashed curves mark the attracting cycles A and B and the repelling cycle R, respectively. The open circle marks the central source, an unstable fixed point, and the arrow marks the cut in (d), which crosses R at $(X,P)=(0.81,-0.47)$ along the outward normal.
(b) Settling probability $p_{\rm B}$, the probability that a coherent preparation reaches B (Sec.~\ref{sec:interfaces}), with its half-level contour $p_{\rm B}=1/2$ (black).
(c) Excitation map $\mathcal E$ (Sec.~\ref{sec:liouvillian}) of the escape fundamental, the least damped escape mode of lowest nonzero frequency (Sec.~\ref{sec:families}), with eigenvalue $\lambda_{\rm esc}=-1.024+0.543i$ and profile overlap $\mathcal O=0.976$ with Eq.~\eqref{eq:profile_main}, where $p_{\rm B}$ is computed from the same Liouvillian (Sec.~\ref{sec:families}). Hue gives the excitation phase $\arg(\mathcal E)$ (colorbar) and saturation scales as $|\mathcal E|^{0.4}$. The black dashed curve marks R and the open circle marks the source. The square and the diamond in (b,c) mark two preparations with $P=0$ and equal $p_{\rm B}=1/2$ but nearly opposite excitation phase (Sec.~\ref{sec:orientation}). Panels (a)--(c) share the same quadrature axes.
(d) Settling probability $p_{\rm B}$ and peak-normalized profiles of $|\mathcal E_{\rm esc}|$ and $\partial_\xi p_{\rm B}$ along the cut, against the signed normal distance $d$ from R on the fluctuation scale, $\xi=\sqrt\aleph\,d$. The guides mark $p_{\rm B}=1/2$ and $\xi=0$ at R. At this occupation $p_{\rm B}(0)\simeq0.57$ and both profiles peak slightly inside R, at $\xi\simeq-0.78$ and $-0.54$.}
\label{fig:concept}
\end{figure*}

\section{Introduction}
\label{sec:introduction}

When a driven nonlinear resonator supports two self-sustained oscillations, its initial state decides which one it reaches~\cite{Marquardt2006,Lorch2014,Kehrer2025,Nowoczyn2026a}.
In the frame rotating with the drive, the mean-field equation of a single mode defines an autonomous flow in the quadrature plane~\footnote{The semiclassical limit is the limit of weak quantum fluctuations, here taken at a fixed classical flow (Sec.~\ref{sec:liouvillian}). Mean-field theory factorizes the moments of the field into a closed equation for $\langle\hat a\rangle$. In the semiclassical limit this equation becomes exact over fixed times and gives the deterministic flow, while quantum fluctuations add diffusion around it.}.
The two oscillations are attracting limit cycles, and a repelling limit cycle can separate their basins [Fig.~\ref{fig:concept}(a)].
Trajectories leave this cycle quickly: in the resonator studied here, the transient mode that describes the departure decays by five orders of magnitude in amplitude during one turn.
In which direction does the resonator move along an orbit that it leaves before completing a turn?

Suppose the resonator is prepared repeatedly in two coherent states at nearly opposite points along the repelling cycle [Fig.~\ref{fig:concept}(b)], and each run records which oscillation is reached after local relaxation but before rare switching.
Both preparations reach either oscillation with probability one half.
They nevertheless excite the same rapidly decaying transient with nearly opposite phases [Fig.~\ref{fig:concept}(c)].
We show that this phase makes a full turn as the preparation is moved once around the cycle and, with the sign of the mode frequency, gives the direction.

The fraction of runs that reach the outer oscillation changes sharply across the repelling cycle, as in classical exit theory~\cite{Maier1996,Berglund2004,Berglund2014,Baudel2017}.
When the phase along each attracting cycle randomizes faster than the state switches between the basins, a slow left eigenoperator of the Liouvillian, the generator of the master equation, fixes these settling probabilities~\cite{Macieszczak2016,Macieszczak2021,Seibold2026sel}, which locate the basin boundary but not the motion along it.
The stationary state has little weight near the repelling cycle under weak quantum fluctuations, whereas attracting cycles dominate it and support slow phase-diffusion modes whose right eigenoperators concentrate near each orbit~\cite{NavarreteBenlloch2017,Dutta2025}.
The eigenvalues alone cannot fix the direction of circulation either, because the Liouvillian of the reflected flow has the same ones (Sec.~\ref{sec:orientation}).
Which eigenoperators resolve a repelling limit cycle, and how do they encode its circulation?

We answer both using an operational spectral description of the Liouvillian~\cite{Seibold2026a}, starting from the Lindblad master equation of the resonator.
For a preparation $\hat\rho$, the left eigenoperator $\hat\ell_k$ gives the excitation amplitude $\Tr(\hat\ell_k^\dagger\hat\rho)$ of mode $k$, and the right eigenoperator $\hat r_k$ gives the shape that the mode adds to the state.
Spectral projectors combine the two~\cite{ThomasFritzsch2026}.
We show that repelling cycles appear in the left eigenoperators of escape modes, which describe how a state departs from the cycle.
Their leading decay rate approaches the transverse Floquet exponent, the rate at which nearby orbits leave the cycle, as for the Ruelle-Pollicott resonances of a hyperbolic periodic orbit in noisy classical flows~\cite{Gaspard2001,Gaspard2002}.
For weak fluctuations, we derive that the slowest escape modes are excited most strongly where the settling probability changes fastest across the cycle.
The slow left eigenoperator thus predicts the excitation profile of much faster modes.
We test this prediction against eigenoperators computed numerically from the master equations of three oscillators, among them noncircular ones without phase-rotation symmetry [Fig.~\ref{fig:concept}(c,d) and Sec.~\ref{sec:families}].
Around the cycle, the excitation phase of the escape fundamental, the least damped escape mode of lowest nonzero frequency, changes by $\pm2\pi$.
This winding times the sign of the mode frequency gives the circulation of the cycle in the drive frame.
The same rule holds for the phase-diffusion modes of attracting cycles, whose left eigenoperators carry the asymptotic phase~\cite{Kato2022,OrtegaTaberner2026} (Sec.~\ref{sec:orientation}).

In the resonator of Fig.~\ref{fig:concept}, we tune the rotation frequency of the repelling cycle through zero.
Over a window the drive locks the cycle and fixed points replace it, and beyond the window it returns reversed, while both attracting cycles keep their direction.
The flows on the two sides share their attractors and the nesting of their cycles, yet no continuous deformation of the plane, even with a reflection, maps one onto the other~\cite{Oshemkov1998}.
A single winding mode can also appear around the locked boundary.
Across this window we therefore assign a circulation only where the escape modes form a comb, with a common decay rate and evenly spaced frequencies.
The positive-frequency escape fundamentals of these combs wind oppositely on the two sides: the repelling cycle turns from co-rotating to counter-rotating with both attracting cycles (Sec.~\ref{sec:locking}).
Across both edges, the stationary state and the slowest decay rate vary smoothly, the latter computed at smaller photon numbers than the reversed combs (Sec.~\ref{sec:stationary}).

\section{Model, semiclassical scaling and modal decomposition}
\label{sec:liouvillian}

We consider a single resonator mode with coherent and parametric drives and multiphoton gain and loss ($\hbar=1$).
In the frame rotating at the drive frequency (the drive frame) and in the rotating-wave approximation,
\begin{equation}
\hat H=h(\hat n)+F(\hat a+\hat a^\dagger)+\tfrac G2(\hat a^{\dagger2}+\hat a^2)\,,
\label{eq:hamiltonian}
\end{equation}
where $F$ and $G$ are real drive amplitudes and $h(\hat n)$ collects the detuning and the Kerr nonlinearities in $\hat n=\hat a^\dagger\hat a$, including the higher-order terms needed for nonmonotonic frequency profiles.
Its level spacing $h(n+1)-h(n)$ is fixed below, and App.~\ref{app:wigner} gives the explicit polynomials.
The state obeys the Lindblad master equation~\cite{Gorini1976,Lindblad1976,Breuer2002}
\begin{equation}
\partial_t\hat\rho=\mathcal L\hat\rho=-i[\hat H,\hat\rho]+\sum_{j}\bigl(\kappa_{j,-}\dissip{\hat a^j}\hat\rho+\kappa_{j,+}\dissip{\hat a^{\dagger j}}\hat\rho\bigr)\,,
\label{eq:master}
\end{equation}
with $\dissip{\hat J}\hat\rho=\hat J\hat\rho\hat J^\dagger-\tfrac12\{\hat J^\dagger\hat J,\hat\rho\}$, and rates $\kappa_{j,-}$ and $\kappa_{j,+}$ for $j$-photon loss and gain, respectively.

We use a one-parameter quantum-to-classical scaling that varies the strength of quantum fluctuations at fixed mean-field flow, as in studies of bistable resonators~\cite{Drummond1980,Risken1988,Vogel1989,Casteels2017a}, parametric oscillators and quantum activation~\cite{Kinsler1991,Marthaler2006,Dykman2007}, limit cycles and quasiperiodic flows~\cite{Seibold2020,Nowoczyn2026,Nowoczyn2026a}, and flow topology~\cite{Seibold2026}.
The dimensionless parameter $\aleph$ sets the occupation scale.
We write $\alpha=\sqrt\aleph\,\tilde\alpha$, with $\tilde\alpha=(X+iP)/\sqrt2$ and $x=|\tilde\alpha|^2$.
As $\aleph$ increases, $\Ft=F/\sqrt\aleph$, $G$, $\kt_{j,\pm}=\aleph^{j-1}\kappa_{j,\pm}$ and the angular-velocity function $\Omega(x)$ stay fixed.
The level spacing $h(n+1)-h(n)=-\Omega((n+1)/\aleph)$ fixes $\Omega(x)$.
This choice aligns the transition midpoint with the Weyl phase-space variable and cancels the $O(\aleph^{-1})$ ordering shift of the Hamiltonian angular drift (App.~\ref{app:wigner}).
To leading order in $1/\aleph$, the scaled mean-field equation for $\tilde\alpha$ (App.~\ref{app:wigner}) is then independent of $\aleph$,
\begin{equation}
\partial_t\tilde\alpha=[\gamma(x)+i\Omega(x)]\tilde\alpha-iG\tilde\alpha^*-i\Ft\,,
\label{eq:flow}
\end{equation}
where $\gamma(x)=\tfrac12\sum_j j(\kt_{j,+}-\kt_{j,-})x^{j-1}$ is the radial gain.

The rescaled operator $\tilde{\hat a}=\hat a/\sqrt\aleph$ obeys $[\tilde{\hat a},\tilde{\hat a}^\dagger]=1/\aleph$, so $1/\aleph$ acts as an effective Planck constant.
We consider zero-temperature vacuum and multiphoton fluctuations.
At fixed net damping, a linear thermal bath only adds constant Gaussian diffusion (App.~\ref{app:wigner}).
Diffusion in the scaled quadratures is of order $1/\aleph$ and vanishes in the semiclassical limit $\aleph\to\infty$.
At this order, operator ordering of the multiphoton channels corrects Eq.~\eqref{eq:flow}: it raises the radial gain by $\delta\gamma(x)$ [Eq.~\eqref{eq:dissip_order}], which can shift a bifurcation.

As our main example, we study a twin-cycle oscillator with one-photon gain, two-photon loss, three-photon gain, and four-photon loss, as in Ref.~\cite{Kehrer2025}, together with a number-dependent Hamiltonian $h(\hat n)$ that includes a sixth-order Kerr term.
With both drives off, $F=G=0$, the scaled intensity and phase obey $\partial_tx=2x\gamma(x)$ and $\partial_t\varphi=\Omega_b(x)$, with
\begin{align}
\gamma(x)&=-c(x-x_1)(x-x_r)(x-x_2)\,,\nonumber\\
\Omega_b(x)&=0.9-\tfrac4{17}(x-x_1)+b(x-x_1)(x-x_2)\,,
\label{eq:twinflow}
\end{align}
$(x_1,x_r,x_2)=(0.15,0.45,1)$ and $c=8$.
The rings at $x_1$ and $x_2$ attract (A and B), and the ring at $x_r$ repels (R).
Each ring is a limit cycle with period $2\pi/|\Omega_b(x)|$ and transverse Floquet exponent $2x\gamma'(x)$, unless its angular velocity vanishes~\footnote{A planar cycle has one transverse Floquet exponent, the period average of the divergence. A nonzero exponent makes the cycle hyperbolic and determines whether it attracts or repels~\cite{Andronov1973a,Peixoto1962}. At a generic fold of cycles the exponent vanishes as an attracting and a repelling cycle merge~\cite{Andronov1973,Kuznetsov2004,Perko2001}. The exit-layer calculation in Sec.~\ref{sec:interfaces} requires a hyperbolic orbit.}.

The coefficient $b$ tunes the frequency of R and leaves the undriven frequencies of A and B fixed.
Ordinary Kerr gives an affine $\Omega(x)$, which keeps $\Omega(x_r)$ between $\Omega(x_1)$ and $\Omega(x_2)$.
The quadratic term $b(x-x_1)(x-x_2)$ comes from the sixth-order Kerr term, cubic in $\hat n$, and is the lowest-degree polynomial that tunes $\Omega_b(x_r)$ linearly in $b$ through zero at fixed $\Omega_b(x_1)$ and $\Omega_b(x_2)$ (App.~\ref{app:wigner}).
A rotating-frame shift changes all three cycle frequencies equally (at $b=0$, a shift by $0.75$ reverses B while A and R keep their direction of circulation; Sec.~\ref{sec:orientation}).

The undriven model is the circular twin-cycle oscillator.
Adding $\Ft=0.05$ with $G=0$ fixes the frame and yields the driven twin-cycle oscillator [Fig.~\ref{fig:concept}(a)], whose repelling cycle reverses across a locking window (Sec.~\ref{sec:locking}).
The noncircular focus-cycle oscillator of Sec.~\ref{sec:families} has a constant $\Omega$ (parameters of all models in App.~\ref{app:models}).
It tests the predicted excitation profiles of the escape modes without rotational symmetry and shows that the exit-layer mechanism needs no sixth-order term.

For a diagonalizable Liouvillian with a unique stationary state, let $\mathcal L\hat r_k=\lambda_k\hat r_k$ and $\mathcal L^\dagger\hat\ell_k=\lambda_k^*\hat\ell_k$ with $\Tr(\hat\ell_k^\dagger\hat r_j)=\delta_{kj}$, $\lambda_0=0$, $\hat r_0=\hat\rho_{\rm ss}$ and $\hat\ell_0=\mathds 1$.
An initial state $\hat\rho_{\rm in}$ evolves as
\begin{equation}
\hat\rho(t)=\hat\rho_{\rm ss}+\sum_{k>0}e^{\lambda_k t}\,\hat r_k\Tr(\hat\ell_k^\dagger\hat\rho_{\rm in})\,,
\label{eq:modal}
\end{equation}
so mode $k$ contributes $D_k(\hat O)E_ke^{\lambda_kt}$ to $\langle\hat O\rangle(t)$, with $D_k(\hat O)=\Tr(\hat O\hat r_k)$ and $E_k=\Tr(\hat\ell_k^\dagger\hat\rho_{\rm in})$~\cite{Minganti2018,Seibold2026a}.
The spectral projector $\hat r_k\Tr(\hat\ell_k^\dagger\,\cdot\,)$ of mode $k$, which is unchanged under $\hat r_k\to c\,\hat r_k$ and $\hat\ell_k\to\hat\ell_k/c^*$, combines the two factors~\cite{ThomasFritzsch2026}.

For a coherent preparation $|\alpha\rangle$, the excitation amplitude defines the excitation map $\mathcal E_k(\alpha)=\langle\alpha|\hat\ell_k^\dagger|\alpha\rangle$.
For any fixed observable with $D_k(\hat O)\ne0$, the modal amplitude is proportional to $\mathcal E_k(\alpha)$.
The right symbol $Q_k(\alpha)=\langle\alpha|\hat r_k|\alpha\rangle/\pi$ gives the contribution of the same mode to the Husimi function.
We call these coherent-state maps the left and right symbols of mode $k$.
\section{Repelling cycles in left eigenoperators}
\label{sec:matching}

\begin{figure*}[t]
\centering
\includegraphics[width=\textwidth]{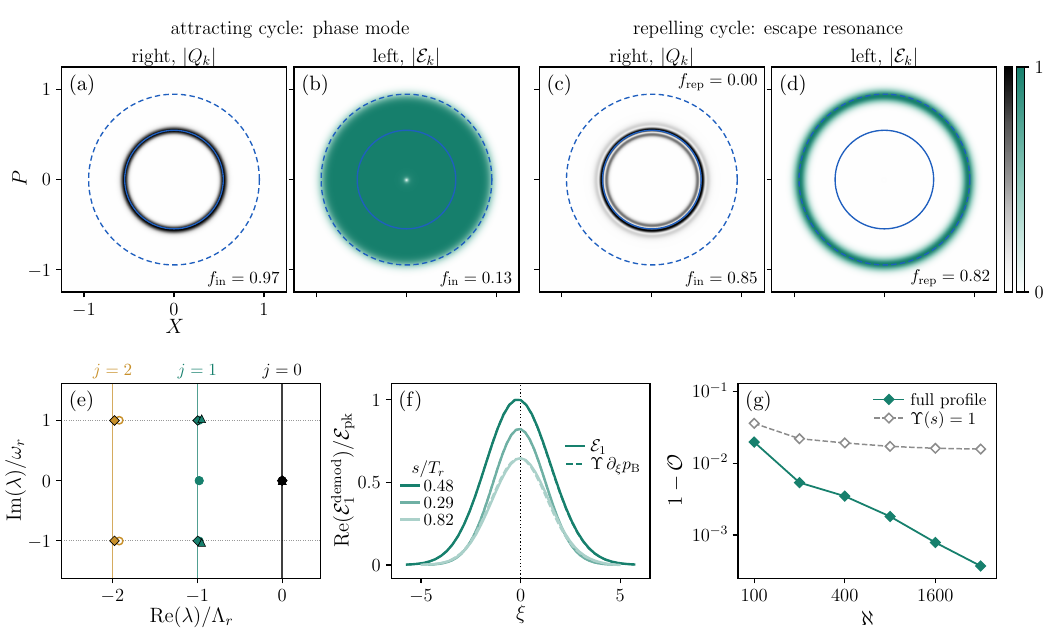}
\caption{\textit{Right phase-diffusion symbols localize on the attractor, and left escape symbols on the repeller.}
(a--d) Circular twin-cycle oscillator ($b=0$, $\aleph=3200$): peak-normalized $|Q_k|$ (gray) and $|\mathcal E_k|$ (green) for the inner phase-diffusion mode (a,b) and escape fundamental (c,d). Weights $f_{\rm in}$ and $f_{\rm rep}$ are the fractions of the squared symbol within $2\sqrt2\,\aleph^{-1/2}$ of A (solid) and R (dashed): $f_{\rm in}=0.97$ for the right phase-diffusion symbol against $0.13$ for its left partner, and $f_{\rm rep}=0.82$ for the left escape symbol. The four maps share the same quadrature axes.
(e) Poles in units of $\Lambda_r$ and $\omega_r$; vertical lines mark the local targets $\Re(\lambda)=-j\Lambda_r$ and dotted lines $\Im(\lambda)=\pm\omega_r$: circles (circular, $\aleph=12800$; open: $j=2$ overtone), diamonds (focus-cycle, $3200$), triangles (driven twin-cycle, $6400$); the zero target ($j=m=0$, the exit-layer symbol $q_0$) is compared with $\lambda_1$, the exchange pole of the population sector, which lies outside the escape family ($j\ge1$). No pole is resolved at $(j,m)=(2,0)$.
(f) Demodulated real escape fundamental (solid) versus fitted $\Upsilon(s)\partial_\xi p_{\rm B}$ (dashed), with $p_{\rm B}$ computed from the same Liouvillian, in the focus-cycle oscillator ($\aleph=3200$) at $s/T_r=0.48$, $0.29$, $0.82$ (in order of decreasing predicted peak, dark to light), divided by the predicted peak $\mathcal E_{\rm pk}$.
(g) Overlap defect $1-\mathcal O$ of the focus-cycle fundamental versus occupation $\aleph$, evaluated over one period and across the orbit tube. The solid curve uses the full profile of Eq.~\eqref{eq:profile_main}, and the dashed curve sets $\Upsilon(s)=1$. At $\aleph\le200$ the conditions that make $p_{\rm B}$ a probability are not met (App.~\ref{app:layer}).}
\label{fig:pair}
\end{figure*}

The stationary state and the right eigenoperators of the phase-diffusion modes concentrate on the attracting cycles.
The left eigenoperators of a separate family of modes, the escape modes, concentrate on the repelling cycle R.
Figure~\ref{fig:pair}(a--d) shows this in the circular twin-cycle oscillator at $\aleph=3200$, whose Liouvillian separates into blocks of fixed charge, the difference $p-q$ for $|p\rangle\langle q|$~\cite{Buca2012,Albert2014,Minganti2018,Minganti2021}.
The right phase-diffusion mode of A has nearly all of its squared symbol $|Q_k|^2$ near the orbit, and its left partner only a small fraction.
The escape fundamental has most of its left weight near R, and its right symbol concentrates near A.
The escape mode is therefore excited near R but contributes to the Husimi function near A.
These left eigenoperators follow from the settling probability across R (Secs.~\ref{sec:interfaces} and \ref{sec:families}), and their phase gives the direction of circulation of R (Sec.~\ref{sec:orientation}).

\subsection{Exit layer of the settling probability}
\label{sec:interfaces}
The excitation profiles of the escape modes follow from the settling probabilities, which are defined on a timescale between local relaxation and exchange between the attractors.
A coherent preparation near R departs toward A or B after a time of order $\ln(\aleph)/(2\Lambda_r)$, where $\Lambda_r$ is the transverse Floquet exponent of R.
This is the time the transverse instability needs to amplify a fluctuation-scale displacement to a fixed distance.
The escape modes describe this departure from R, whereas a rare switch between the attractors must first bring the state to the vicinity of R~\cite{Nowoczyn2026a}.
Subsequent phase mixing, the spreading of the phase along the attracting cycles by phase diffusion, takes a time of order $\aleph$, whereas exchange between the attractors is exponentially slow in $\aleph$ and is governed by the real eigenvalue $\lambda_1$~\cite{Seibold2026a}.

The settling probabilities are the quantum counterpart of the forward committor of a classical diffusion, the probability of reaching a neighborhood of B before reaching one of A~\cite{E2006}, which has also been defined for open quantum systems~\cite{Brown2024,Anderson2024}.
We compute the settling probabilities from the slow population sector of the Liouvillian.
When phase mixing is fast compared with exchange, the stationary and exchange right eigenoperators at $\lambda_0=0$ and $\lambda_1$ span the two-dimensional population sector containing the phase-mixed metastable states.
Following Ref.~\cite{Seibold2026a}, we use the dual operators $\hat\eta_{\rm A}$ and $\hat\eta_{\rm B}$, the combinations of $\mathds 1$ and $\hat\ell_1$ with unit response to the metastable state at A or B and zero response to the other~\cite{Macieszczak2016,Macieszczak2021}, so that $\hat\eta_{\rm A}+\hat\eta_{\rm B}=\mathds 1$.
The resulting weights $p_a(\hat\rho)=\Tr(\hat\eta_a\hat\rho)$ sum to one and are the settling probabilities on the phase-mixed plateau before appreciable exchange whenever the spectral-separation and positivity checks of App.~\ref{app:interfaces} hold [Fig.~\ref{fig:concept}(b)].
They refer to the metastable states, without target sets chosen in advance, so at finite $\aleph$ they can differ from a committor by small corrections.

To calculate $p_{\rm B}$ near R, we use the adjoint generator in coordinates adapted to a hyperbolic periodic orbit.
Let $s$ be elapsed time along the orbit, increasing in the direction of motion, $d$ the signed normal distance in the scaled quadrature plane (positive outward), and $\xi=\sqrt\aleph\,d$ the distance on the fluctuation scale.
To leading order at fixed $\xi$, the adjoint phase-space generator is
\begin{equation}
K_0=\partial_s+\mu_\perp(s)\xi\partial_\xi+\tfrac12D_\perp(s)\partial_\xi^2\,,
\label{eq:kzero}
\end{equation}
where $\mu_\perp(s)$ is the local expansion rate normal to the orbit, the normal projection of the Jacobian of the drift, and $D_\perp(s)$ the normal Wigner diffusion coefficient before the overall $1/\aleph$ scaling.
The period average of $\mu_\perp$ is the transverse Floquet exponent: $-\Lambda_a$ for an attracting cycle and $+\Lambda_r$ for a repelling cycle, with $\Lambda_a,\Lambda_r>0$.

The expectation of $\hat\eta_{\rm B}$ changes on the exchange timescale, which is exponentially long in $\aleph$, so at leading order its Wigner symbol $q_0$ solves $K_0q_0=0$.
It matches to zero on the inner side of R and to one on the outer side.
With the phase $\theta=\omega_rs$, where $\omega_r=2\pi/T_r>0$ and $T_r$ is the period of R,
\begin{equation}
q_0=\Phi\bigl(\xi/\sqrt{v(\theta)}\bigr)\,,\qquad
\omega_rv'(\theta)=2\mu_\perp(\theta)v(\theta)-D_\perp(\theta)\,,
\label{eq:layer_main}
\end{equation}
where $\Phi$ is the standard normal cumulative distribution function and $v$ the positive periodic solution.
The region over which $q_0$ changes is the exit layer.
Its variance $v$ is the diffusion accumulated along the future orbit, discounted by the transverse expansion, and stays finite even where $\mu_\perp(\theta)$ changes sign (App.~\ref{app:layer}).
The same layer appears in the classical exit problem through an unstable cycle~\cite{Maier1996,Berglund2004,Berglund2014}.
Here it is the leading symbol of a Liouvillian dual operator, with the Wigner diffusion of the multiphoton channels in $D_\perp$.

A coherent preparation smooths the layer with its Gaussian Wigner function, so $p_{\rm B}\simeq\Phi(\xi/\sqrt{v+\tfrac12})$ and the layer has width $[(v+\tfrac12)/\aleph]^{1/2}$ in $d$.
An outward displacement from the half level by one vacuum quadrature standard deviation raises $p_{\rm B}$ by $\Phi(1/\sqrt{2v+1})-\tfrac12$ at leading order.
A displacement on the scale of the vacuum fluctuations therefore produces a finite change in the settling probability as $\aleph\to\infty$, as in a latching amplifier~\cite{Siddiqi2004,Vijay2009}.
Because the width grows with $v$, the normal sensitivity $\partial_\xi p_{\rm B}$ is largest at leading order where $v(\theta)$ is smallest.
The first correction to $K_0$ shifts the half level off R by $d_{1/2}\simeq\mathcal C(\theta)/\aleph$, a factor $\aleph^{-1/2}$ below the width.
Operator ordering supplies most of this bias $\mathcal C(\theta)$ in the models where we decompose it (App.~\ref{app:layer}).
The weighted normal derivatives of this layer give the leading local profiles of the escape modes.

\subsection{Escape modes as derivatives of the settling probability}
\label{sec:families}\label{sec:identifiability}
The local escape modes are weighted normal derivatives of the exit layer, and the first derivative peaks where the settling probability changes fastest.
In the linearized motion around R, during a time $t$ an initial displacement grows by the factor $A_t=\exp[\int_0^t\mu_\perp(s+u)\dd u]$, and each noise kick grows for the time that remains.
Dividing the final displacement by $A_t$ therefore turns all kicks into one random shift of the initial displacement, whose variance approaches $v(s)$ of Eq.~\eqref{eq:layer_main}.
The preparation reaches B if the shifted displacement points outward, which gives $p_{\rm B}$.
It is still close to R at time $t$ only if the shifted displacement lies in an interval around zero whose width is proportional to $1/A_t$.
The probability of this is the width times the probability density of the shifted displacement at zero, and this density is $\partial_\xi p_{\rm B}$.
In each period the width shrinks by the factor $e^{-\Lambda_rT_r}$, so an instability of the cycle appears as a decaying mode, excited in proportion to the slope of the settling probability.

To resolve this departure into modes, we use the periodic factor $\Upsilon(s)=\exp[\int_0^s(\mu_\perp(u)-\Lambda_r)\dd u]$, which compares the expansion along a noncircular orbit with its mean.
Differentiating $K_0q_0=0$ $j$ times gives $K_0\partial_\xi^jq_0=-j\mu_\perp(s)\partial_\xi^jq_0$, so the local Weyl profiles of the duals $\hat\ell^\dagger$
\begin{equation}
\Upsilon(s)^j\,e^{im\omega_rs}\,\partial_\xi^j q_0
\label{eq:derivative}
\end{equation}
are local eigenfunctions of $K_0$ with the eigenvalues
\begin{equation}
\lambda_{j,m}^{\rm loc}=-j\Lambda_r+im\omega_r\,,\qquad j\ge1,\quad m\in\mathbb Z\,.
\label{eq:resonance_main}
\end{equation}
At $j=0$ only $m=0$ matches both sides of the layer, because for $m\ne0$ the function $e^{im\omega_rs}q_0$ oscillates on the outer side and for generic frequencies cannot be continued to an attracting cycle (App.~\ref{app:localresonances}).
This leaves the zero mode $q_0$ of $K_0$, the symbol of the dual $\hat\eta_{\rm B}$, which is built from $\mathds 1$ and the slow exchange mode, whose eigenvalue $\lambda_1$ is zero up to corrections exponentially small in $\aleph$.

The lowest oscillating harmonic of the escape family ($j=1$, $m=\pm1$) is the escape fundamental, and the family $j=1$, $m\in\mathbb Z$, is the escape comb.
The targets of Eq.~\eqref{eq:resonance_main} are the Ruelle-Pollicott resonances of a hyperbolic periodic orbit~\cite{Gaspard2001,Gaspard2002,Tantet2020}, whose left co-resonant states in the noiseless flow lie on the stable manifold~\cite{Dang2020}, here the cycle itself.
Weak noise gives them a finite width: at unstable periodic points of noisy maps the adjoint modes are Gaussians and their derivatives~\cite{Lippolis2010,Cvitanovic2012}.
Equation~\eqref{eq:derivative} is the counterpart for a cycle of a flow, with phase harmonics and the modulation $\Upsilon(s)^j$, and expresses the modes through $q_0$.
In exit problems with an absorbing boundary on the orbit the local modes vanish there~\cite{Naeh1990,Holcman2014,DaoDuc2014}.
Without absorption, as here, $\partial_\xi q_0$ is a Gaussian peaked on the orbit.

Smoothing Eq.~\eqref{eq:derivative} with the Gaussian Wigner function of a coherent state, which commutes with $\partial_\xi$ to leading order, turns $q_0$ into $p_{\rm B}$ and predicts the excitation maps of the escape modes,
\begin{equation}
\mathcal E_{j,m}(\alpha)\simeq\mathcal N_{j,m}\,\Upsilon(s)^j\,e^{im\omega_rs}\,\partial_\xi^jp_{\rm B}(\alpha)\,,
\label{eq:profile_main}
\end{equation}
where $(s,\xi)$ are the orbit coordinates of $\alpha$ near R.
The modulation $\Upsilon(s)^j$ and the phase advance $m\omega_rs$ follow from the mean-field drift on R, and the layer shape and width from the drift and diffusion there [Eq.~\eqref{eq:layer_main}].
In the comparisons below we compute $p_{\rm B}$ from the slow population sector of the same Liouvillian.
Only the complex constant $\mathcal N_{j,m}$, set by the normalization of the left eigenoperator, is fitted.
The construction yields local weak-noise quasimodes if the normal diffusion, the period and the Floquet exponent are finite and nonzero and the orbit has a neighborhood wide compared with the layer and free of other invariant sets (App.~\ref{app:localresonances}).
Stochastic spectral convergence results for Anosov and gradient Morse-Smale flows~\cite{Dyatlov2015,Dang2021} do not establish convergence for these Liouvillians, so we test the identification of individual Liouvillian poles by comparing their eigenvalues and excitation profiles with the local predictions (App.~\ref{app:localresonances}).
We locate poles close to the local targets in all three oscillators [Fig.~\ref{fig:pair}(e)].

In the circular twin-cycle oscillator the distance of the escape fundamental to its target falls as $\aleph$ grows from $3200$ to $12800$, consistent with an approximately $1/\aleph$ scaling (App.~\ref{app:layer}).
Proximity to the target alone does not identify the escape fundamental: at $\aleph=3200$ the pole nearest to the target is the second transverse mode of A.
We therefore identify the escape fundamental by its left weight on R.
At $\aleph\ge3200$ the escape fundamental of this oscillator agrees closely with that of a Fokker-Planck operator with the ordering-corrected drift and the leading Wigner diffusion, so the construction carries over to classical diffusion (App.~\ref{app:classicalfp}).
At these occupations quantum fluctuations enter the escape modes through the vacuum and multiphoton Wigner diffusion and through the ordering correction of the drift.

The noncircular focus-cycle oscillator tests the periodic factor $\Upsilon(s)$ in Eq.~\eqref{eq:profile_main}.
Its mean-field radial gain is $\gamma(x)=-4(x-0.3)(x-1)$, with $\Omega=1.5$, $\Ft=0.1$, and $G=0.6$.
The repelling orbit is a tilted oval along which $\Upsilon(s)$ varies by nearly a factor of two.
Its $p_{\rm B}$ follows the predicted coherent-state layer at three orbit phases [Fig.~\ref{fig:profiles}(a)].
We compare the modes with Eq.~\eqref{eq:profile_main} using the modulus $\mathcal O$ of the normalized complex inner product over a tube of a few layer widths around R (App.~\ref{app:layertests}).
At $\aleph=3200$ the escape fundamental of the focus-cycle oscillator lies close to its target, and its excitation map agrees with the full profile to within a part in a thousand [Fig.~\ref{fig:pair}(f,g)].
Omitting $\Upsilon(s)$ raises the defect $1-\mathcal O$ by more than an order of magnitude [Fig.~\ref{fig:pair}(g)].
A phase proportional to arclength would deviate far more than the residual of the elapsed-time phase [Fig.~\ref{fig:profiles}(c)].
The $j=2$, $m=1$ escape mode of this oscillator also follows its predicted profile closely [Fig.~\ref{fig:profiles}(b)].

In the driven twin-cycle oscillator at $b=2$ the escape fundamental also agrees with Eq.~\eqref{eq:profile_main} at $\aleph=6400$, with an overlap within a percent of one (App.~\ref{app:layertests}).
On the normal cut of Fig.~\ref{fig:concept}(a), at $\aleph=3200$, its peak-normalized modulus closely follows the peak-normalized derivative $\partial_\xi p_{\rm B}$, and both peaks lie slightly inside R [Fig.~\ref{fig:concept}(d)].
The phase of the identified escape fundamental advances by $2\pi$ along R, which Sec.~\ref{sec:orientation} turns into the direction of circulation of R.

\subsection{Direction of circulation from the excitation winding}
\label{sec:orientation}
The excitation phase of the escape fundamental winds once around R, and the winding times the sign of the mode frequency gives the direction of circulation of R.
The winding is needed because the eigenvalues do not carry the direction by themselves.
Complex conjugation in the Fock basis, which replaces $\hat H$ by $-\hat H^*$ and conjugates the jump operators, reflects $P$ and reverses the circulation of every cycle while preserving their relative directions.
The reflected generator has the conjugate spectrum, which coincides with the original eigenvalue set by Hermiticity preservation.
The absolute circulation in a chosen frame therefore cannot be read from the unlabeled Liouvillian eigenvalue set alone.
With phase-rotation symmetry the charge of each mode supplies the missing label, in the frame rotating with the local oscillator (the detection frame), but the coherent drive breaks that symmetry.

We measure the excitation-phase winding on a counterclockwise loop in the fixed quadrature plane.
Let $\varepsilon=+1$ for counterclockwise and $\varepsilon=-1$ for clockwise circulation of R in the $(X,P)$ plane.
The profile of Eq.~\eqref{eq:derivative} advances its phase by $2\pi m$ during one period along the orbit.
On the geometric loop traversed counterclockwise the excitation phase therefore winds $w=m\varepsilon$ times.
The same holds on any loop that can be deformed into R without crossing a zero of the excitation map.
For the escape fundamental, $m=\pm1$, this gives
\begin{equation}
\varepsilon=w\,\sgn(\Im(\lambda))\,,
\label{eq:sense_rule}
\end{equation}
the direction of circulation of R from an identified escape fundamental in the semiclassical limit (identification test in Sec.~\ref{sec:escapewinding}).
Choosing the conjugate pole reverses both $w$ and $\Im(\lambda)$ and leaves $\varepsilon$ unchanged.

In the driven twin-cycle oscillator the excitation phase of the escape fundamental winds once counterclockwise around R, $w=+1$, and $\Im(\lambda_{\rm esc})>0$ gives counterclockwise circulation [Fig.~\ref{fig:concept}(c)].
This winding compares different preparations, and a single transient need not last for a full oscillation: here the decay time is less than a tenth of the period.
The two preparations marked in Fig.~\ref{fig:concept}(b,c) show what the phase adds to the settling probability.
For a coherent preparation $\alpha$ and a Hermitian observable $\hat O$, a complex-conjugate pair of modes contributes
\begin{equation}
\delta\langle\hat O\rangle_k(t)=2\,\Re\bigl[D_k(\hat O)\,\mathcal E_k(\alpha)\,e^{\lambda_kt}\bigr]
\label{eq:pair_signal}
\end{equation}
to the signal.
The ratio of its complex amplitudes for two preparations is the ratio of their excitations $\mathcal E_k$, independent of the observable and of the normalization of the mode.
Both marked preparations lie on the half level and reach A and B with equal probability, yet this ratio has a phase close to $\pi$ (App.~\ref{app:measurement}).
In the difference of their signals the stationary state and the exchange mode cancel, because equal $p_{\rm B}$ means equal excitation of the exchange mode, whereas the escape fundamental remains.
Other modes remain as well, among them the slow phase-diffusion modes, so its phase still has to be separated from theirs (Sec.~\ref{sec:dictionary}).
At $\aleph=3200$, the focus-cycle oscillator and the clockwise control, a noncircular model whose R circulates clockwise (Table~\ref{tab:models}), give opposite escape-mode windings while the outer attracting cycle circulates counterclockwise in both (App.~\ref{app:combtest}).
The signed frequency $\nu=\Im(\lambda)/w$ equals $\Omega_r=\varepsilon\omega_r$ in the local prediction for each nonzero harmonic.
In the twin-cycle oscillators the escape frequencies at finite $\aleph$ shift toward those of the attractors, in the circular one by an amount of order $10^2/\aleph$ (App.~\ref{app:lockingdetails}), so $\nu$ can differ from $\Omega_r$ even when the inferred sign agrees.

The direction of circulation refers to the drive frame when $F\ne0$ or $G\ne0$, and to the detection frame when $F=G=0$.
At zero drive a common frame shift changes the individual frequencies, and possibly the class, and leaves their differences invariant.
The topological statements of Sec.~\ref{sec:locking} therefore concern the driven cut, where the drive fixes the frame.
The flow-topology classifications of Refs.~\cite{Villa2025,Gomez2026,Seibold2026} count clockwise rotation as positive (App.~\ref{app:convention}).

At an attracting cycle it is the right symbols that concentrate near the orbit, with targets $-j\Lambda_a+im\omega_a$ ($j\ge0$, $\omega_a=2\pi/T_a$).
The $j=0$ branch describes phase diffusion, with decay rates $m^2\Gamma_\varphi$ and $\Gamma_\varphi\propto\aleph^{-1}$.
The parallel branches with $j\ge1$ describe transverse relaxation~\cite{NavarreteBenlloch2017,Dutta2025,Kato2022}.
The left partners encode asymptotic phase and amplitude~\cite{Guckenheimer1975,Thomas2014,Schwabedal2013,Kato2021,Kato2024}.
At a repelling cycle the leading escape family instead keeps the finite decay rate $\Lambda_r$ as noise vanishes, and its left excitation maps concentrate near the orbit.
At leading order, reversing the drift relates the two cases (App.~\ref{app:localresonances}).

The direction of circulation $\varepsilon$ extends the chirality used to label foci in driven resonators~\cite{Villa2025,Seibold2026}, and in mean-field theory the sign of a cycle frequency also labels phases of an open Dicke model~\cite{Yegovtsev2026}.
At a stable focus, $w\,\sgn(\Im(\lambda))$ reduces to this chirality, and where a repelling cycle shrinks onto a focus the escape pole continues into a focus mode with the same sign of $\Im(\lambda)$ (App.~\ref{app:dictionary}).
For an attracting cycle it reduces to the winding of the quantum asymptotic phase~\cite{Winfree2001,Mauroy2012,Thomas2014,Kato2022,OrtegaTaberner2026} (App.~\ref{app:layer}).

When an observable detects the pole, the modal amplitude $D_k(\hat O)\mathcal E_k(\alpha)$ winds as $\mathcal E_k(\alpha)$ does, so preparation-resolved transients carry the direction of circulation in principle.
Section~\ref{sec:dictionary} discusses when it can be extracted.

\begin{figure*}[t]
\centering
\includegraphics[width=\textwidth]{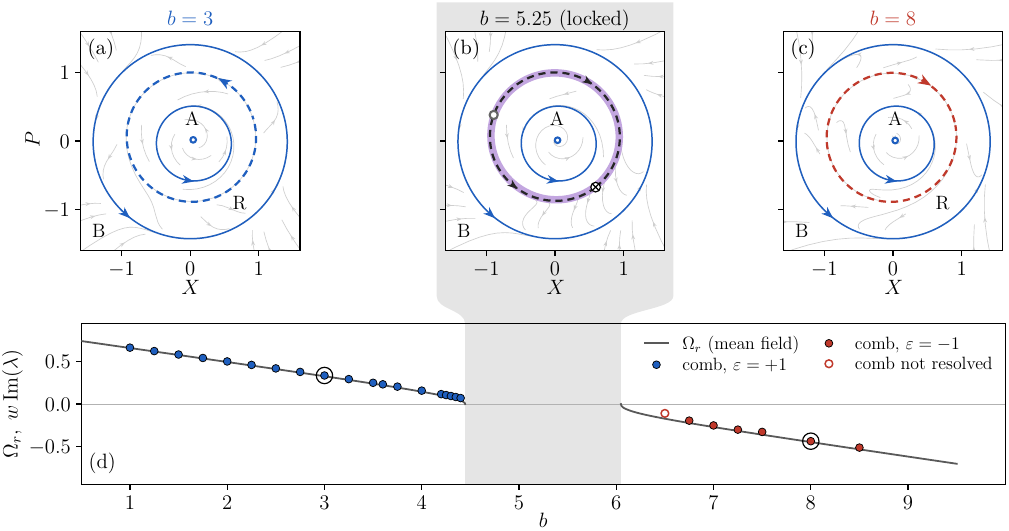}
\caption{\textit{The repelling cycle reverses while the attracting cycles retain their directions.}
Driven twin-cycle oscillator ($\Ft=0.05$).
(a--c) Mean-field phase portraits below, inside, and above the locking window. Blue and red denote counterclockwise and clockwise circulation, solid curves the attracting cycles A and B, and gray streamlines the flow. The colored dashed curve in (a,c) is the repelling cycle R. The black dashed curve in (b) is the basin boundary of the locked flow, whose two arcs both lead from the source node (gray open circle) to the saddle ($\otimes$). The purple band under it is the half level $p_{\rm B}=1/2$ computed at $\aleph=3200$, which stays closed although no repelling cycle exists. The blue open circle is the central source focus.
(d) Mean-field signed frequency $\Omega_r$ (line), which vanishes at both edges of the window, and the signed frequency $w\,\Im(\lambda)$ of loop-localized poles, whose excitation concentrates on the half level of $p_{\rm B}$ (Sec.~\ref{sec:escapewinding}), outside the window (circles). Below the window $\aleph=12800$. Above it, where the comb is resolved only at larger $\aleph$ near the edge, $\aleph=51200$, except $25600$ at $b=7.5$ and $8.5$. The shaded band marks the mean-field locking window and opens onto the locked portrait (b). Filled circles are escape fundamentals, the $m=1$ members of the least damped comb (a triplet $m=0,1,2$ or longer) that passes the test of Sec.~\ref{sec:escapewinding} (blue: $\varepsilon=+1$, red: $\varepsilon=-1$). The open circle at $b=6.5$, where the test fails at every $\aleph$ computed, is not assigned a direction of circulation: it marks, at the winding found for it, the $m=1$ member of the rejected triplet that comes closest to passing (App.~\ref{app:lockingdetails}). App.~\ref{app:lockingdetails} lists the scan at all $\aleph$. Locked points are tested separately (App.~\ref{sec:blind}). Rings mark the values of $b$ shown in Fig.~\ref{fig:matchedcombs}.}
\label{fig:locking}
\end{figure*}

\begin{figure*}[t]
\centering
\includegraphics[width=\textwidth]{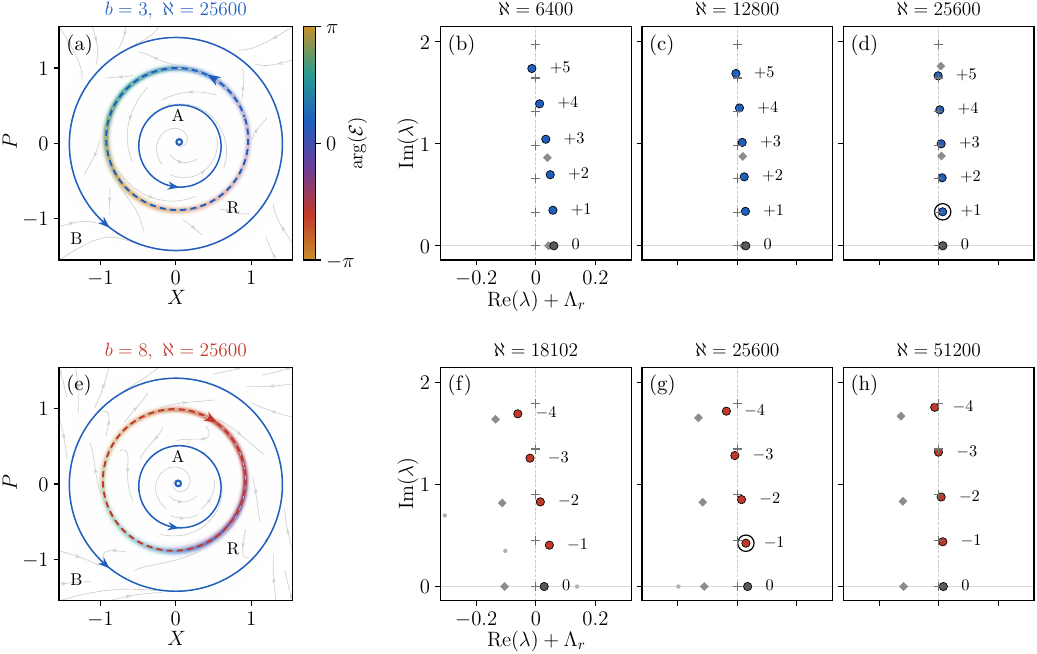}
\caption{\textit{The escape fundamental winds once around R and heads an evenly spaced row of poles that approaches the local targets of R as $\aleph$ grows.}
Driven twin-cycle oscillator, $\Ft=0.05$, at $b=3$ (top row), below the locking window of Sec.~\ref{sec:locking}, where R circulates counterclockwise, and at $b=8$ (bottom row), above it, where R circulates clockwise.
Blue marks counterclockwise and red clockwise circulation and the corresponding sign of $w$.
(a,e) Excitation maps of the positive-frequency escape fundamentals at the same occupation scale $\aleph=25600$ (ringed in (d,g)). Hue gives the phase $\arg(\mathcal E)$ (colorbar), and saturation scales as $|\mathcal E|^{0.4}$. Gray streamlines show the mean-field flow. A and B are the inner and outer attracting cycles (solid), R is the repelling cycle between them (dashed), arrows mark their circulation, and open circles mark the central source.
(b--d, f--h) Liouvillian poles near $-\Lambda_r$ at increasing $\aleph$, where $\Lambda_r>0$ is the mean-field transverse Floquet exponent of R, the rate at which nearby orbits move away from it, and $|\Omega_r|$ its angular frequency; the abscissa is shifted by $\Lambda_r$.
Plus signs are the local targets $-\Lambda_r+im|\Omega_r|$.
Large points are the accepted comb (Sec.~\ref{sec:escapewinding}), the least damped passing triplet $m=0,1,2$ and further poles that continue its windings with decay rate and spacing within $10\%$ and $15\%$ of those of the triplet, labeled by their winding $w$ along the half level of $p_{\rm B}$, the loop of the comb test (blue $w>0$, red $w<0$, gray $w=0$); at $\Im(\lambda)>0$ the sign of $w$ is the direction of circulation of R.
Gray diamonds are loop-localized poles within $0.06$ of the row of A at $-2\Lambda_a+in\Omega_a$, where $\Lambda_a$ and $\Omega_a$ are the transverse decay rate and angular frequency of A; these poles fail the comb test (App.~\ref{app:combtest}). Small gray dots are other loop-localized poles.
Only $\Im(\lambda)\ge0$ is shown: each complex pole has a conjugate partner $\bar\lambda$ with winding $-w$, which gives the same direction of circulation.
The $b=8$ row starts at a larger $\aleph$ because the comb forms later there (App.~\ref{app:lockingdetails}).}
\label{fig:matchedcombs}
\end{figure*}
\section{Reversal of the repelling cycle through locking}
\label{sec:controls}\label{sec:locking}\label{sec:classification}

\subsection{Locking window and change of flow class}
\label{sec:lockwindow}

In the driven twin-cycle oscillator, the repelling cycle disappears into a saddle and a source node across a locking window and reappears with reversed direction of circulation, while both attracting cycles keep rotating the same way [Fig.~\ref{fig:locking}(a--c)].
Photon numbers alone cannot show such a reversal, as the undriven model illustrates.
At zero drive the number-diagonal Hamiltonian drops out of the charge-zero generator.
The circular oscillators at $b=2$ and $b=8$ therefore have identical photon-number dynamics for any common initial state, although R circulates in opposite directions in the detection frame (Sec.~\ref{sec:orientation}).
Adding $\Ft=0.05$ fixes the frame and locks the motion near the zero of $\Omega_b(x_r)$, which $b$ tunes (Sec.~\ref{sec:liouvillian}).
Reversing the deterministic flow maps locking near R to the locking of an attracting oscillator~\cite{Pikovsky2001,Walter2014,Strogatz2024}.
The undriven angular velocities of A and B are $0.9$ and $0.7$ for all $b$, and both cycles keep rotating through the locking window.

The reversal cannot happen without fixed points.
Take two closed curves, just outside A and just inside B, which the flow crosses transversally.
Add up the directions of circulation $\varepsilon=\pm1$ of the cycles between them, with a plus sign for attracting and a minus sign for repelling cycles.
While no fixed point lies between the curves and the flow keeps crossing them in the same direction, this signed sum cannot change under a continuous deformation of the flow (App.~\ref{app:dictionary_sense}).
Between A and B the only cycle is R, so the sum equals $-\varepsilon_{\rm R}$, and reversing R while A and B persist changes it by two.
Fixed points must therefore enter the annulus between the curves, and on this cut they enter through the locking window.

The locking window is bounded by the folds of the stationary-point condition $x[\gamma(x)^2+\Omega_b(x)^2]=\Ft^2$, at $b_L^-=4.447$ and $b_L^+=6.048$.
At the lower saddle-node bifurcation on an invariant circle (SNIC), the counterclockwise repelling cycle gives way to a saddle and a source node.
On the cut $\Ft=0.05$ the upper edge is also a SNIC, where a clockwise repelling cycle appears.
At both edges the computed period of R diverges as $|b-b_L^\pm|^{-1/2}$, as expected at a SNIC, whereas a homoclinic loop would give a logarithmic divergence (App.~\ref{app:lockingdetails}).
In the locked state the stable separatrices of the saddle come from the node and form the common boundary of the basins of A and B.
The unstable separatrices of the saddle lead to A and B.
On this boundary the flow runs from the node to the saddle along both arcs, so the boundary has no direction of circulation [Fig.~\ref{fig:locking}(b)].

Whether two structurally stable planar flows are topologically equivalent is decided by graphs that record the arrangement of fixed points, separatrices, and periodic orbits~\cite{Peixoto1973,Oshemkov1998,Kruglov2018}.
In driven resonators such graphs classify fixed-point regimes, tested in experiment~\cite{Villa2025} and extended to the quantum regime~\cite{Seibold2026}, and limit-cycle regimes~\cite{Mutschler2026,Gomez2026}.
Here we use a decorated tree, which has one vertex for each cycle and one for each region into which the cycles cut the plane, and which records the nesting, stability and circulation of the cycles (Fig.~\ref{fig:trees} and App.~\ref{app:dictionary}).
Each cycle carries its own direction of circulation, as in the orientation labels of Ref.~\cite[Sec.~II~C]{Mutschler2026} and the molecules of Ref.~\cite[Fig.~4(d)]{Gomez2026}, because flows with the same Peixoto graph are inequivalent when neighboring cycles co-rotate in one and counter-rotate in the other~\cite{Oshemkov1998}.
For a planar flow that points inward at infinity and has a single hyperbolic fixed point and $k$ hyperbolic cycles, the cycles are nested around that fixed point.
The ordered list $(\varepsilon_1,\ldots,\varepsilon_k)$, from the innermost cycle outwards, fixes the class up to orientation-preserving orbit equivalence (App.~\ref{app:completeness}).

At $b=3$, R co-rotates with A and B, and at $b=8$ it counter-rotates [Fig.~\ref{fig:locking}(a,c)].
The two flows are inequivalent even up to reflection because reflection preserves the relative directions of nested cycles (App.~\ref{app:completeness}).
The driven Kerr model of Ref.~\cite{Gomez2026} supports only co-rotating cycles, because its angular velocity is an affine function of its radial gain (App.~\ref{app:moves}).

\subsection{Escape combs on both sides of the window}
\label{sec:escapewinding}

Below the window the positive-frequency escape fundamentals wind $+1$ and above it $-1$ [Fig.~\ref{fig:locking}(d)], as the excitation maps at $b=3$ and $b=8$ show at the same $\aleph$ [Fig.~\ref{fig:matchedcombs}(a,e)].
The positive-frequency phase-diffusion modes of A and B keep winding $+1$ at all sampled values of $b$ near the edges, at $\aleph=3200$ and $6400$ (App.~\ref{app:lockingdetails}).
The first two harmonics advance by one and two turns in opposite directions at $b=3$ and $b=8$ and follow the elapsed time on R (Fig.~\ref{fig:harmonics} in App.~\ref{app:lockingdetails}).
The excitation maps agree closely with Eq.~\eqref{eq:profile_main}, whereas the same prediction with reversed phase has an overlap below one half with either map (App.~\ref{app:lockingdetails}).

A winding is a property of one mode on a loop, and it does not prove that the loop is a periodic orbit.
Inside the locking window the half-level contour of $p_{\rm B}$ remains closed [Fig.~\ref{fig:locking}(b)], and locked controls, flows in which drive-locked fixed points have replaced R, support modes that wind around this boundary (App.~\ref{app:combtest}).
A mode of an attracting cycle can also wind on the boundary, there not necessarily in the direction of its own cycle (App.~\ref{app:combtest}).
The simplest criterion, the winding screen, keeps the most localized winding pole.
When it is guided by the mean-field target of R, every pole it keeps in the tested models has the classical sign, but most of them miss the classical frequency, and the screen also accepts locked flows (App.~\ref{app:combtest}).
Equation~\eqref{eq:sense_rule} therefore needs a pole that belongs to a rotating orbit, which we identify either by matching its excitation profile to Eq.~\eqref{eq:profile_main} or by resolving its escape comb.

The local targets of the first transverse escape branch ($j=1$) share a decay rate and have evenly spaced frequencies and consecutive windings $w=m\varepsilon$.
The comb test looks for this row on a loop, the level line $p_{\rm B}=1/2$.
It requires members $m=0,1,2$ with consecutive windings, excitations that concentrate on the loop, and nearly equal decay rates, spacings, and loop contrasts, where the loop contrast measures this concentration (App.~\ref{app:combtest} lists all steps and thresholds).
The contrasts are compared because in the local prediction the members of one row share the same normalized modulus, which removes rows of poles that belong to an attractor and meet the other tolerances by coincidence (Fig.~\ref{fig:combcontrast}).
The test treats both winding signs alike and never uses the sign of the mean-field frequency of R.
The mean-field flow enters only through the two reference rings between which the loop is sought at $\aleph\ge6400$, the attracting cycles, and through $|\Omega_r|$, which sets the frequency range of the search.
Assigning an accepted comb to R also requires comparing its decay rate with $\Lambda_r$, which excludes a single accepted comb (App.~\ref{app:lockingdetails}).

Combs of this form are resolved on both sides of the locking window, where R circulates in opposite directions [Fig.~\ref{fig:matchedcombs}].
At $b=3$ and $b=8$ the comb approaches the local targets of R as $\aleph$ grows, and at the largest $\aleph$ shown it agrees with them to within a few percent in decay rate and spacing (App.~\ref{app:lockingdetails}).

Below the window, at $\aleph\ge6400$, the comb is resolved at every sampled $b$ up to the mean-field edge (App.~\ref{app:lockingdetails}).
Near this edge the comb spacing exceeds $|\Omega_r|$ by up to about a factor of two, so the direction of circulation of R is resolved before its frequency (App.~\ref{app:lockingdetails}).
Above the window, the resolved range extends toward the edge as $\aleph$ grows, from $b=7.75$ at $\aleph=12800$ to $6.75$ at $51200$.
The sampled points at $b=6.25$ and $6.5$, near the edge, remain unresolved up to the largest $\aleph$ computed there.
We attribute the late onset mainly to the small $|\Omega_r|$ just above the edge: the comb spacings are small there and are compressed further by the finite-$\aleph$ frequency shift (App.~\ref{app:lockingdetails}).

The comb test also rejects the winding modes of the locked boundary.
At the locked point $b=5.9$, the complex loop-localized poles fail the comb test, and nearly all of its real poles match local targets of both the saddle and the source node, so they do not separate the two reliably (App.~\ref{app:lockingdetails}).
In a scan of locked points at $\aleph=800$--$6400$, the comb test accepts none, although the winding screen assigns an orbit to most of them (Table~\ref{tab:blind}).

Without mean-field input, a blind scan of $30$ rotating cases reconstructs the nesting and directions of the cycles from the stationary Husimi function, $p_{\rm B}$ and the winding screen (App.~\ref{sec:blind}).
It returns the classical result in $21$ cases and the opposite direction in none, and it abstains or stays incomplete in the other nine (Table~\ref{tab:blind}).
The comb is resolved in only four of these cases, all co-rotating, so the evidence for the counter-rotating case is the comb test with the mean-field inputs named above.
The construction needs scale separation: near a double homoclinic loop of the Kerr resonator of Ref.~\cite{Gomez2026}, the conditions under which $p_{\rm B}$ is a settling probability fail at all tested points (App.~\ref{app:lockingdetails}).

\subsection{Stationary state and slowest decay across the window}
\label{sec:stationary}

\begin{figure}[t]
\centering
\includegraphics[width=\columnwidth]{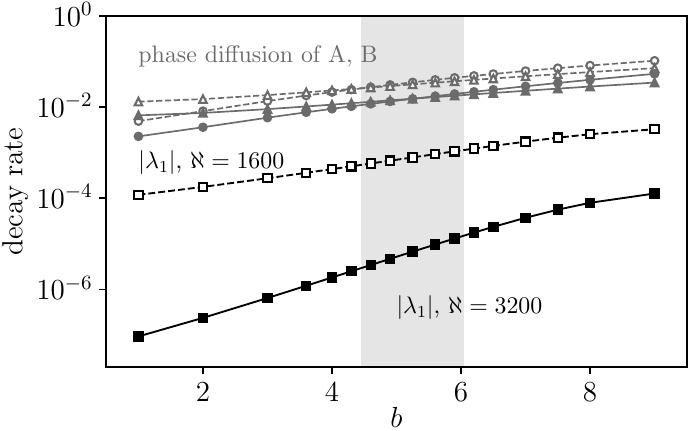}
\caption{\textit{The slowest decay rates vary smoothly across the locking window.}
Driven twin-cycle oscillator at $\aleph=1600$ (open symbols, dashed) and $3200$ (filled symbols, solid).
Slowest decay rate $|\lambda_1|$ (squares) and decay rates of the phase-diffusion modes of A (circles) and B (triangles).
The gray band marks the mean-field window.}
\label{fig:lockingcontrols}
\end{figure}

The stationary state and the slowest decay rate show no resolved feature at either edge of the window, although the flow class changes.
Both attractors persist through the SNICs.
At $\aleph=1600$ and $3200$, $|\lambda_1|$ grows smoothly and monotonically with $b$ and stays well below the phase-diffusion rates, which also vary smoothly across both edges (Fig.~\ref{fig:lockingcontrols}).
At the occupations $\aleph\ge12800$ of the combs resolved above the window, $|\lambda_1|$ is too small to be resolved, and we test the stationary state~\cite{Kessler2012,Minganti2018} there in two parts (App.~\ref{app:lockingdetails}).
The state of the outer basin moves linearly with $b$ through both edges, at the same rate at all occupations tested.
The weight inside the basin boundary, computed at $\aleph=1600$ and $3200$, falls with $\aleph$ at every sampled $b$ without a feature at either edge, and extrapolated exponentially it is negligible at the comb occupations.

The stationary state itself stays near the same attractor throughout $1\le b\le9$, and at $\aleph=1600$ and $3200$ its trace distance to the one at $b=3$ varies smoothly across both edges (App.~\ref{app:lockingdetails}).
Rearrangements of flows with limit cycles can also redirect quantum transients while leaving the low-lying spectrum largely insensitive, as in the model of Ref.~\cite{Gomez2026}.
Fixed-point chirality reorganizations at finite occupation provide a separate example of a change without gap closure~\cite{Seibold2026}.

The deterministic bifurcations change the basin boundary only in a region of low stationary weight.
At both edges the saddle and the source node appear on, or disappear from, the closed curve that the cycle traced, so the boundary remains closed and only the motion along it changes.
At the sampled locked points the tangential rates at the two fixed points are small compared with the normal repulsion, consistent with a normally hyperbolic boundary that moves continuously through the window (App.~\ref{app:lockingdetails}).

\subsection{Reading out the direction of circulation}
\label{sec:dictionary}

In an experiment the direction of circulation can be measured without resolving a mode, from the initial drift of $\langle\hat a\rangle$ after a coherent preparation, which contains neither $\Lambda_r$ nor the excitation profile.

This initial rate of change gives the drift at finite $\aleph$, including its ordering correction and the smoothing by the coherent state.
On the closed curve between A and B where the radial part of this drift vanishes, its angular part has one sign when no fixed point lies between A and B.
If the radial part changes sign once on each ray, this sign is the direction of circulation of R in the finite-$\aleph$ drift.
Zeros of the angular part on that curve are fixed points.
On the cut $\Ft=0.05$, for $1\le b\le9$, they occur only in the locking window, which the ordering correction shifts and widens at small $\aleph$, so the drift also separates an orbit from a locked boundary (App.~\ref{app:measurement}).
This separation is specific to the cut, since at larger drive a clockwise R can coexist with a saddle and a source (App.~\ref{app:measurement}).
At the resolved combs of Fig.~\ref{fig:locking} where we evaluated the exact drift, its sign agrees with the direction that the combs assign (App.~\ref{app:measurement}).

Resolving the escape fundamental in an experiment is harder.
A stationary correlation spectrum weights each mode by the stationary state, as in the measurement of focus chirality~\cite{Seibold2026}, and here the residue of the escape fundamental is two to three orders of magnitude smaller than those of the phase-diffusion modes (App.~\ref{app:measurement}).
In preparation-resolved traces the mode contributes through the modal amplitude $D_k(\hat O)\mathcal E_k(\alpha)$~\cite{Seibold2026a}.
In a simulated phase-rotation-symmetric control, in which the repelling ring circulates opposite to the attractors, a calibrated fit with the pole positions supplied identifies the sign of its frequency in $95\%$ of synthetic records, and the symmetry fixes the winding (App.~\ref{app:measurement}).
Without this symmetry, a fit to simulated heterodyne records of the driven twin-cycle oscillator, restricted to the shots that are still near R, returns the direction of circulation at $b=3$ and $b=8$, but not the poles, and it finds a winding inside the locking window as well (App.~\ref{app:measurement}).
Such records therefore show the transport along the basin boundary without resolving an escape mode, and the comb test remains a test on computed spectra.
Binary attractor counts after coherent preparations need no spectral estimate.
Recorded after departure from R and before exchange between the basins, they measure $p_{\rm B}$ and the offset $\mathcal C/\aleph$ of its half level from R, and thus test the exit layer from which the escape modes derive (Sec.~\ref{sec:interfaces}).
\section{Conclusion}
\label{sec:conclusion}

Two coherent states can lead to either of two coexisting oscillations with equal probability and still excite the same Liouvillian mode with nearly opposite phases.
The probability tells how far across the repelling cycle a preparation lies, and the phase tells where along the cycle it lies.
As the preparation is moved once around the cycle, the phase of the escape fundamental, the least damped escape mode of lowest nonzero frequency, winds once.
This winding times the sign of the mode frequency gives the direction of circulation in the drive frame, which the eigenvalues alone cannot fix.

Under weak quantum fluctuations, attracting cycles appear in the right eigenoperators of slow phase-diffusion modes~\cite{NavarreteBenlloch2017,Dutta2025}.
We have shown that repelling cycles appear in the left eigenoperators of escape modes, whose leading decay rate stays finite in the semiclassical limit.
The two parts of the spectrum are linked: using classical exit theory~\cite{Maier1996,Berglund2004}, we derived that the slowest escape modes are excited in proportion to the rate at which the settling probability changes across the cycle, weighted along the orbit.
The slow mode that fixes this probability thereby predicts the excitation profile of modes that decay much faster.

The profile and the winding rule hold for any weak diffusion, so a classical noisy oscillator has them too.
Here we computed the modes from the master equation, which also fixes what enters the profile.
Gain and loss set the diffusion, a coherent state carries vacuum fluctuations that broaden the profile by a fixed amount, and operator ordering shifts the basin boundary itself.

When the drive locks the repelling cycle and releases it with the opposite circulation, the attracting cycles keep theirs, and the flow changes its topological class.
The escape modes, which form a regular comb in frequency on both sides of the window, detect this change: their positive-frequency fundamentals wind oppositely.
A single winding mode does not suffice, because it can also appear around the locked boundary.
The stationary state and the slowest decay rate vary smoothly across both edges, the latter computed at smaller photon numbers than the reversed combs.
At the edges the period of the cycle diverges and our derivation fails.
Whether the escape modes there merge into real modes, mix with other decays, or leave the boundary is the main open question, which spectra closer to the edges at weaker fluctuations could settle.

In experiments, the initial drift of the field after coherent preparations gives the direction of circulation without resolving a mode (Sec.~\ref{sec:dictionary}).
In superconducting circuits, two-photon~\cite{Leghtas2015} and four-photon loss~\cite{Vanselow2026} have been engineered and three-photon down-conversion has been observed~\cite{Chang2020}, while the incoherent three-photon gain of the model remains to be engineered.
Switching measurements already record which attractor a preparation reaches~\cite{Siddiqi2004}, and noise-activated jumps between coexisting limit cycles have been observed~\cite{Margiani2026}.
Saddle cycles of coupled resonators are a natural next step, since near an orbit with several unstable directions the shape of the initial quantum fluctuations can also steer basin selection, as found for a fixed point of the Dicke model~\cite{Seibold2026mpemba}, and quasiperiodic flows follow~\cite{Cosme2025,Nowoczyn2026}.
A repelling cycle decides which attractor a preparation reaches long before any rare switch between them.
Its escape eigenoperators reveal the cycle, its direction of circulation, and changes of flow topology that we do not resolve in the stationary state.

\begin{acknowledgments}
I thank the poster session participants at the workshop \emph{Limit Cycles and Synchronization Go Quantum},
held at the Max Planck Institute for the Physics of Complex Systems in Dresden, for insightful discussions.
I gratefully acknowledge funding from the Deutsche Forschungsgemeinschaft (DFG, German Research Foundation) through
the Heisenberg Programme (Project No.~449653034) and SFB 1432 (Project No.~425217212).
\end{acknowledgments}

\appendix

\section{Model, scaling and ordering}
\label{app:wigner}\label{app:models}\label{app:convention}

This appendix lists the rates and Hamiltonians of the oscillators and derives the ordering correction used in Sec.~\ref{sec:liouvillian}.

\textit{Drift and diffusion.} We use $\tilde\alpha=(X+iP)/\sqrt2=\alpha/\sqrt\aleph$ with $[\hat X,\hat P]=i/\aleph$ and $x=|\tilde\alpha|^2$.
A coherent state has Wigner variance $1/(2\aleph)$ per quadrature.
For the channels of Eq.~\eqref{eq:master} the radial gain and the isotropic diffusion coefficient of the Weyl symbol are
\begin{align}
 \gamma(x)&=\tfrac12\sum_j j(\kt_{j,+}-\kt_{j,-})x^{j-1}\,,\nonumber\\
 D_\perp(x)&=\tfrac12\sum_{j}j^2(\kt_{j,+}+\kt_{j,-})x^{j-1}\,,
 \label{eq:drift_diffusion}
\end{align}
and the diffusion enters the backward generator as $(D_\perp/2\aleph)\nabla^2$.
Table~\ref{tab:models} gives the oscillators of the main text.
The Supplemental Material (SM)~\cite{SM} lists the control models, numerical methods and further tests (\SMsec{app:models}).

\textit{Ordering correction of the gain.} The adjoint dissipator acting on $\hat a$ gives $-j\hat a^{\dagger j-1}\hat a^j/2$ for $j$-photon loss and $j\hat a^j\hat a^{\dagger j-1}/2$ for gain.
To leading order in $1/\aleph$, their Weyl symbols add to the radial gain
\begin{equation}
 \delta\gamma(x)=\frac1{4\aleph}\sum_{j\ge2}j^2(j-1)(\kt_{j,+}+\kt_{j,-})x^{j-2}\,,
 \label{eq:dissip_order}
\end{equation}
to which gain and loss contribute with the same sign.
One-photon channels, and with them a linear thermal bath at fixed net damping, contribute nothing, because their jump operators are linear in $\hat a$ and add only constant Gaussian diffusion.

\textit{Hamiltonian.} For a prescribed angular velocity $\Omega(x)$ we choose the level spacing
\begin{equation}
 h(n+1)-h(n)=-\Omega((n+1)/\aleph)\,,\label{eq:spacing_rule}
\end{equation}
which reproduces $\Omega(x)$ in the Wigner drift through $O(\aleph^{-1})$. For $\Omega(x)=w_0+w_1x+w_2x^2$ it gives, up to a constant,
\begin{equation}
 h(\hat n)=-w_0\hat n-\frac{w_1}{2\aleph}\hat n(\hat n+1)-\frac{w_2}{6\aleph^2}\hat n(\hat n+1)(2\hat n+1)\,,
 \label{eq:h_cubic}
\end{equation}
a detuning, a Kerr and a sixth-order Kerr term.
The angular velocity $\Omega_b(x)$ of Eq.~\eqref{eq:twinflow} has this form, and at R it gives $\Omega_b(x_r)\simeq0.829-0.165b$.
\SMSec{app:semiclassics} compares this choice with the bare Kerr Hamiltonian and with a midpoint spacing.

\textit{Higher-order terms.} A term of derivative order $k$ in the Weyl generator scales as $\aleph^{1-k}$.
In a layer of width $\aleph^{-1/2}$ each normal derivative counts as $\aleph^{1/2}$, so the term contributes at order $\aleph^{1-k/2}$.
Drift and diffusion therefore form the leading generator $K_0$, third-derivative terms enter at relative order $\aleph^{-1/2}$, and higher ones later.
The leading results of the main text use only drift and diffusion.
Higher-derivative terms can enter the exponentially small rate $\lambda_1$ and the stationary weights at leading order in the exponent.
Two resonators with nearly equal settling weights can then select opposite stationary states~\cite{Seibold2026sel}.

\textit{Sign convention.} A positive angular velocity means counterclockwise rotation in the $(X,P)$ plane, and we plot the member of a conjugate pole pair with $\Im(\lambda)>0$ unless stated otherwise.
Refs.~\cite{Villa2025,Gomez2026,Seibold2026} count clockwise rotation as positive (\SMsec{app:semiclassics}).

\begin{table*}[t]
\caption{Oscillators of the main text. All obey Eq.~\eqref{eq:flow}, and channels not listed vanish. The cubic gain and $\Omega_b(x)$ are those of Eq.~\eqref{eq:twinflow}.}
\label{tab:models}
\begin{ruledtabular}
\begin{tabular}{@{}llllp{.27\textwidth}@{}}
Name & Radial gain & Angular velocity & Drives & Scaled rates\\
\hline
Circular twin-cycle oscillator & cubic & $\Omega_b(x)$ & none & $\kappa_{1,+}=1.08$, $\kt_{2,-}=5.34$, $\kt_{3,+}=128/15$, $\kt_{4,-}=4$\\
Driven twin-cycle oscillator & cubic & $\Omega_b(x)$ & $\Ft=0.05$ & as above\\
Focus-cycle oscillator & $-4(x-0.3)(x-1)$ & $1.5$ & $\Ft=0.1$, $G=0.6$ & $\kappa_{1,-}=2.4$, $\kt_{2,+}=5.2$, $\kt_{3,-}=8/3$\\
Clockwise control & $-4(x-0.3)(x-1)$ & $1+12x(x-1)$ & $\Ft=0.2$ & as above\\
\end{tabular}
\end{ruledtabular}
\end{table*}

\section{Exit layer and escape modes}
\label{app:layer}\label{app:interfaces}\label{app:localresonances}\label{app:layertests}

This appendix derives the exit layer and the escape modes of Secs.~\ref{sec:interfaces} and \ref{sec:families} and states the conditions under which they hold.

\textit{When $p_{\rm B}$ is a probability.} The dual operators satisfy $\hat\eta_{\rm A}+\hat\eta_{\rm B}=\mathds 1$ and $\Tr(\hat\eta_a\hat\sigma_b)=\delta_{ab}$, where $\hat\sigma_{\rm A}$ and $\hat\sigma_{\rm B}$ are the phase-mixed metastable states~\cite{Seibold2026a}.
We read $p_{\rm B}=\Tr(\hat\eta_{\rm B}\hat\rho)$ as an approximate settling probability only when
\begin{enumerate}
\itemsep0pt
\item[(i)] the slowest rate outside the population sector, including the phase-diffusion rates, exceeds $|\lambda_1|$ at least tenfold,
\item[(ii)] no eigenvalue of $\hat\eta_{\rm A}$ or $\hat\eta_{\rm B}$ lies below $-10^{-2}$,
\item[(iii)] $\|\hat\sigma_a\|_1-1\le0.15$ for both states.
\end{enumerate}
The thresholds are conventions and allow small negative weights, whereas an exact probability for every preparation requires $0\le\hat\eta_{\rm B}\le\mathds 1$.
If a condition fails, the half level of $p_{\rm B}$ is only a contour in phase space.
For the weights alone, condition (i) can use the radial relaxation rate.
It then holds from $\aleph\approx200$ in the focus-cycle oscillator and from $\aleph\approx800$ in the circular twin-cycle oscillator, where the full form holds from $\aleph\approx1100$.
Condition (ii) holds in the focus-cycle oscillator at $\aleph=3200$ and fails at $\aleph=100$ and $200$.
In the driven twin-cycle oscillator all three conditions hold at $b=2$, $3$ and $8$ for $\aleph=3200$ and $6400$, and inside the locking window at $b=5.25$ for $\aleph=3200$.
The case closest to the thresholds is $b=8$ at $\aleph=3200$, where the lowest eigenvalue is $-8\times10^{-4}$ and the largest excess in (iii) is $1.3\times10^{-3}$.
At $b=8$ and $\aleph=800$, conditions (i) and (ii) fail.
At $\aleph=6400$ and $b=2$, $3$ the exchange eigenvalue lies below the numerical floor, $|\lambda_1|<10^{-11}$, so condition (i) holds by a margin that the computation does not resolve. The values one at B and zero at A still fix $p_{\rm B}$ there, as App.~\ref{app:combtest} explains.

\textit{From the Liouvillian to $K_0$.} The Weyl symbol of an operator evolved by $\mathcal L^\dagger$ obeys a backward equation with drift $\bm f$, diffusion $D_\perp/(2\aleph)$ and the smaller terms counted in App.~\ref{app:wigner}.
Let $s$ be the time along the cycle, which increases along the motion also for a clockwise orbit, and $d$ the normal distance, positive outward.
The drift then acts as $\partial_s+\mu_\perp(s)d\,\partial_d$ plus terms of second order in $d$, with $\mu_\perp=\bm e_n\cdot(J\bm e_n)$ for the Jacobian $J$ of the drift and the unit normal $\bm e_n$.
For $\xi=\sqrt\aleph\,d$ of order one, only this linear drift and the normal diffusion survive as $\aleph\to\infty$, which gives $K_0$ of Eq.~\eqref{eq:kzero}.

\textit{Layer.} Inserting $q_0=\Phi(\xi/\sqrt{v(s)})$ into $K_0q_0=0$ leaves $\partial_sv=2\mu_\perp v-D_\perp$, whose only periodic solution is
\begin{equation}
v(s)=\int_s^\infty D_\perp(u)
 \exp\!\left[-2\int_s^u \mu_\perp(z)\,\dd z\right]\dd u\,.
 \label{eq:variance}
\end{equation}
It is positive and finite for every repelling cycle, because $\mu_\perp$ averages to $\Lambda_r>0$ over a period, even where $\mu_\perp(s)$ is negative on part of the orbit (tested on such an orbit in \SMsec{app:layertests}).

\textit{Escape modes.} The commutator $[\partial_\xi^j,K_0]=j\mu_\perp(s)\partial_\xi^j$ applied to $K_0q_0=0$ gives $K_0\partial_\xi^jq_0=-j\mu_\perp(s)\,\partial_\xi^jq_0$.
The factor $\Upsilon(s)^j$, with $\partial_s\Upsilon=(\mu_\perp-\Lambda_r)\Upsilon$, replaces $-j\mu_\perp(s)$ by its average $-j\Lambda_r$, and the phase $e^{im\omega_rs}$ adds $im\omega_r$.
These two factors give Eqs.~\eqref{eq:derivative} and \eqref{eq:resonance_main}.
The profiles with $j\ge1$ decay on both sides of the cycle and match zero in both basins.

For $j=0$ and $m\ne0$ the profile $e^{im\omega_rs}q_0$ does not decay on the outer side.
Outside the layer it would continue as a function that oscillates at $m\omega_r$ along every trajectory.
Near an attracting cycle of frequency $\omega_a$ such a function is single valued only if $m\omega_r$ is a multiple of $\omega_a$, which fails for generic frequencies.

\textit{Attracting cycles.} At an attracting cycle the roles of the factors are exchanged: the right eigenoperators are Gaussian tubes around the orbit and the left ones are polynomials in $\xi$, with targets $-j\Lambda_a+im\omega_a$.
For $j=0$ the leading decay rate is $m^2\langle\nabla\Theta^TD\,\nabla\Theta\rangle_T/(2\aleph)$, with $\Theta$ the asymptotic phase, $\nabla\Theta\cdot\bm f=\omega_a$.
At leading order the left phase-diffusion eigenfunction is $e^{im\Theta}$, so its excitation map winds $m$ times along the cycle in its direction of circulation.
The two cases are related by reversing the drift: $K_0=\bar{\mathcal L}_0-\mu_\perp(s)$, where $\bar{\mathcal L}_0$ is the forward generator, for densities with respect to $\dd s\,\dd\xi$, of the drift-reversed flow, for which a repelling cycle attracts.
The local backward operator at the repeller and the forward operator of the drift-reversed tube thus differ by the local transverse expansion term.
They give the same Gaussian transverse shape for the profile of the escape fundamental and for the stationary transverse density of the reversed flow.

\textit{Paired projectors.} In the circular twin-cycle oscillator the projector-based Fock-basis density $C_n=r_{n+1,n}\ell^*_{n+1,n}$ of Ref.~\cite{ThomasFritzsch2026} follows the increment $q(n+1)-q(n)$ of the number-chain committor $q(n)$, the probability that the photon-number dynamics started at $n$ reaches photon numbers of at least $\aleph$ before photon numbers of at most $0.15\,\aleph$ (normalized overlap $0.990$ at $\aleph=12800$).
Its right factor $|r_{n+1,n}|$ alone peaks on the inner attracting cycle.
The separate factors of Ref.~\cite{Seibold2026a} thus place the excitation of the mode and its contribution to the state on different cycles.
\SMsec{app:layertests} gives the formal right partner of the escape fundamental.

\textit{Validity.} The construction needs nonzero normal diffusion, a finite period, a nonzero Floquet exponent, and a neighborhood of the cycle that is wide compared with the layer and free of other invariant sets.
It yields approximate eigenfunctions of the generator near the cycle.
That an eigenvalue of the full Liouvillian lies at the target is a separate, numerical statement.
In the circular twin-cycle oscillator the escape pole separates from the modes of the inner region near $\aleph\approx2500$.
At $\aleph=1600$ the best candidate still carries unit weight there (\SMsec{app:models}).
At $\aleph=3200$ the pole nearest to the target of the escape fundamental, at distance $0.076$, is the second transverse mode of A, whose right eigenoperator has weight $0.96$ on A. This pole approaches the target $-2\Lambda_a+i\omega_a$ of A as $\aleph$ grows.

\textit{Coherent and Gaussian preparations.} A coherent preparation replaces $v$ by $v+\tfrac12$ and leaves $\Upsilon(s)^j$ and the phase unchanged at leading order.
Centered Gaussian fluctuations on the half level, of any covariance shape, populate both attractors equally in the leading linearized layer, because the exit layer is one-dimensional and their normal marginal is symmetric.
In a two-dimensional unstable plane, the anisotropy of initial quantum fluctuations instead selects among competing basins and can bypass slow metastable switching~\cite{Seibold2026mpemba}.

\textit{Size of the corrections.} The next term $K_1$ of the generator enters at relative order $\aleph^{-1/2}$.
Its parts (curvature and shear of the drift, the ordering drift, the gradient of $D_\perp$ and the third-derivative term) are all odd under $\xi\to-\xi$, whereas $K_0$ is even.
For a simple, isolated local eigenvalue, first-order perturbation theory therefore gives no shift of $\lambda^{\rm loc}_{j,m}$, and if the expansion is regular the first correction to the eigenvalue is of order $\aleph^{-1}$.
This order agrees with the approach to the targets in Sec.~\ref{sec:families}.
In the circular twin-cycle oscillator the distance of the escape fundamental to its target is $0.115$, $0.053$ and $0.026$ at $\aleph=3200$, $6400$ and $12800$, and its product with $\aleph$ falls from $370$ to $330$.
The profiles themselves change at order $\aleph^{-1/2}$.
The overlap defect is quadratic in this change and hence of order $\aleph^{-1}$, and the half level shifts by $d_{1/2}=\mathcal C(s)/\aleph$.
In the focus-cycle oscillator the predicted orbit mean of $\mathcal C$ is $-4.85$, of which operator ordering supplies $-4.40$.
The measured mean is $-4.84$ for $\aleph=800$--$3200$.
\SMSec{app:layertests} gives $\mathcal C$ and further tests.

\begin{figure*}[t]
\centering
\includegraphics[width=\textwidth]{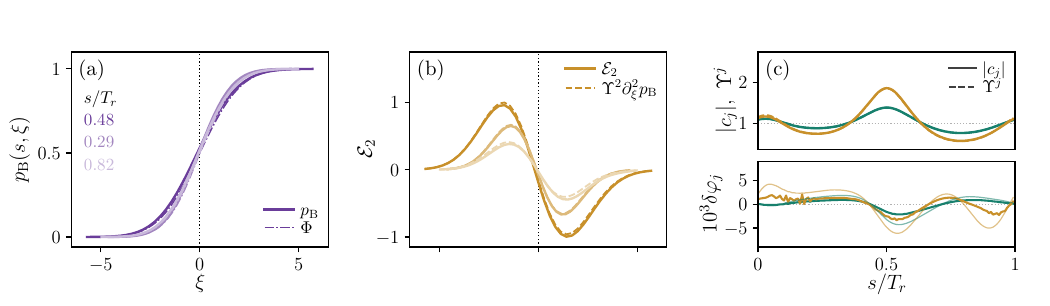}
\caption{\textit{Focus-cycle exit-layer and overtone tests ($\aleph=3200$).}
(a) Settling probability $p_{\rm B}$ vs.\ coherent-state layer $\Phi$ at three orbit phases.
(b) Demodulated $j=2$, $m=1$ escape mode vs.\ fitted $\Upsilon(s)^2\partial_\xi^2 p_{\rm B}$ at the same phases (normalized to the predicted peak; overlap defect $3.8\times10^{-3}$).
(c) Normalized amplitudes $|c_j(s)|$ vs.\ $\Upsilon(s)^j$, where the largest value of $\Upsilon(s)$ is $1.83$ times the smallest (green: $j=1$; ochre: $j=2$) and residual phase $\delta\varphi_j$ (thin: $\aleph=1600$). For $j=1$ the residual of the elapsed-time phase is at most $2\times10^{-3}$\,rad in modulus at $\aleph=3200$, against a deviation of $0.29$\,rad for a phase proportional to arclength (Sec.~\ref{sec:families}).}
\label{fig:profiles}
\end{figure*}

\textit{Overlap.} For the comparisons in Fig.~\ref{fig:pair}(g), $\mathcal O$ is the modulus of the normalized inner product of $\mathcal E_{j,m}$ and the right-hand side of Eq.~\eqref{eq:profile_main}, with $p_{\rm B}$ and its normal derivatives computed from the exchange mode of the same Liouvillian.
The product is taken in $\dd\xi\,\dd s$ over one period and $|\xi|\le3.5\sqrt{v(s)+1/2}$, and one complex constant is fitted.
Figure~\ref{fig:profiles} tests the layer, the overtone and the phase along the orbit, and \SMfig{fig:overlapbenchmark} compares all three oscillators.
At each phase the coefficient $c_j(s)$ in Fig.~\ref{fig:profiles}(c) is the complex least-squares projection of $\mathcal E_j$ onto $\partial_\xi^jp_{\rm B}$ on that cut.
The phase residual is $\arg(c_j(s))-\omega_rs$ after unwrapping and removal of a constant phase.
For Gaussian profiles an overlap of $0.98$ allows a width difference of about $30\%$.
At $\aleph=3200$ the focus-cycle escape fundamental, $\lambda=-1.516+1.359i$, lies $0.007$ from its target and has $\mathcal O=0.9996$, a defect of $3.7\times10^{-4}$ that rises to $1.6\times10^{-2}$ for $\Upsilon(s)=1$ [Fig.~\ref{fig:pair}(g)].
With the leading Gaussian layer in place of the computed $p_{\rm B}$, the overlap is $0.9993$.
In the driven twin-cycle oscillator at $b=2$ the escape fundamental has $\mathcal O=0.976$ at $\aleph=3200$ and $0.993$ at $6400$.
With the leading Gaussian layer in place of the computed $p_{\rm B}$, the overlap at $\aleph=3200$ is $0.935$.
The first number tests the relation between the exchange mode and the escape mode, and the second also tests the leading-order layer, whose corrections are thus the larger part of the defect at this occupation.

\textit{Classical diffusion.}\label{app:classicalfp} The derivation uses only drift and diffusion.
In the circular oscillator at $b=0$ and $8$, the escape fundamental of the charge-one Liouvillian block agrees to $10^{-4}$ for $\aleph\ge3200$ with that of a Fokker-Planck operator with drift $[\gamma+\delta\gamma+i\Omega_b]\tilde\alpha$ and diffusion $D_\perp/(2\aleph)$.
Without $\delta\gamma$ the pole moves by $0.03$ at $\aleph=3200$.
Additive noise is tested in \SMsec{app:classicalfp}.

\section{Identifying an escape comb}
\label{app:combtest}

This appendix states the test of Sec.~\ref{sec:escapewinding} as one list, explains why the winding alone is not enough, and gives the outcomes of the blind and locked scans.

\textit{Comb test.} A set of poles is accepted as the escape comb of R if it passes the following steps.
\begin{enumerate}
\itemsep0pt
\item \textit{Loop.} The loop is the contour $p_{\rm B}=1/2$. It is located on radial rays as the half level of the slowest real left eigenoperator, rescaled on each ray to zero and one at two reference rings. The rings are the ridges of the stationary Husimi function up to $\aleph=3200$, which includes all rotating points of the blind scan, and the mean-field attracting cycles from $\aleph=6400$ on, where the Husimi function usually has a single ridge. Calibration on each ray and the global calibration of Sec.~\ref{sec:interfaces} give the same loop (see below).
\item \textit{Winding.} The winding $w$ of the excitation phase is the same on the loop and on its displacements by $\pm\aleph^{-1/2}$.
\item \textit{Localization.} The loop contrast, the mean of $|\mathcal E|$ over equal steps of the polar angle on the loop divided by its mean over the square $|X|,|P|\le1.8$, exceeds $10$ for each member.
\item \textit{Row.} The members $m=0,1,2$ have windings $0,\sigma,2\sigma$ with one common sign $\sigma=\pm1$. The largest of the three decay rates exceeds the smallest by at most $10\%$, and the larger of the two spacings exceeds the smaller by at most $10\%$. The $m=0$ member is real ($|\Im(\lambda)|<10^{-3}$) and the spacings exceed $0.02$.
\item \textit{Common profile.} The largest of the three contrasts is at most $1.3$ times the smallest. Any factor between $1.15$ and $1.7$ leaves every outcome of the blind and locked scans unchanged, and in the scan of App.~\ref{app:lockingdetails} it changes only the points $b=9.25$ and $9.5$ at $\aleph=6400$.
\item \textit{Order.} If several triplets pass, the one with the smallest mean decay rate is the comb. It is extended by poles of winding $k\sigma$ whose decay rate lies within $10\%$ of this mean and whose frequency lies within $15\%$ of one mean spacing from $k$ mean spacings.
\end{enumerate}
The direction of circulation of R is then $w\,\sgn(\Im(\lambda))$ of the $m=1$ member.
The test compares poles with each other.
The mean-field flow enters only through the rings at $\aleph\ge6400$ and through the range of $\Im(\lambda)$ that is searched.

The dual $\hat\eta_{\rm B}$ of Sec.~\ref{sec:interfaces} is one combination of $\mathds 1$ and $\hat\ell_1$ for the whole plane, whereas step 1 rescales on each ray.
The two loops coincide if $p_{\rm B}$ is constant along each reference ring.
At $b=3$, $5.25$ and $8$, where we computed both, they differ by at most $0.15\,\aleph^{-1/2}$ at $\aleph=800$ and by less than $10^{-3}\,\aleph^{-1/2}$ at $\aleph=3200$ and $12800$.
At the largest occupations $\lambda_1$ lies below the numerical floor and the solver returns two independent combinations of $\mathds 1$ and $\hat\ell_1$.
The rescaling removes any admixture of $\mathds 1$, so the loop does not depend on which combination is used.
The winding on the loop is well resolved: for the maps of Fig.~\ref{fig:matchedcombs}(a,e), sampled at $240$ angles, the smallest modulus on the loop is $0.08$ and $0.11$ of the largest, and no phase step exceeds $0.04$\,rad.

\begin{figure}[t]
\centering
\includegraphics[width=0.77\columnwidth]{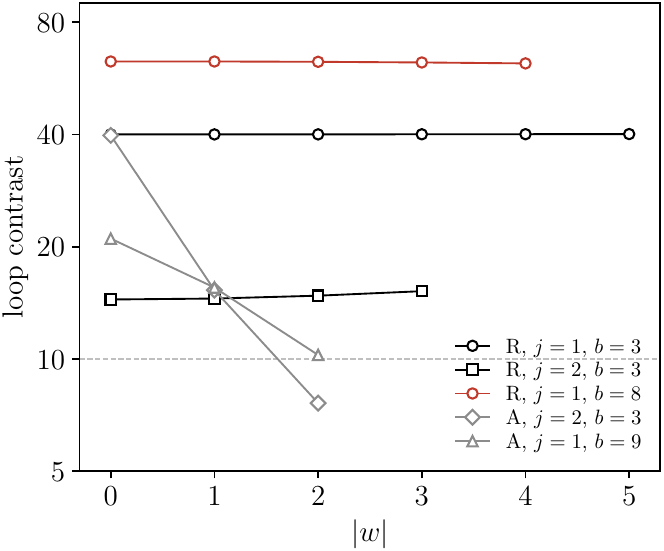}
\caption{\textit{Members of one row of R share one loop contrast, while rows of A lose contrast along the row.}
Driven twin-cycle oscillator.
Loop contrast of each member against $|w|$ for the escape comb ($j=1$) and the $j=2$ row of R at $b=3$, the escape comb at $b=8$ ($\aleph=25600$), the row of A near $-2\Lambda_a$ at $b=3$, and the $j=1$ row of A at $b=9$ ($\aleph=12800$ unless stated).
The dashed line marks the threshold $10$ of the comb test.}
\label{fig:combcontrast}
\end{figure}

Step 5 separates R from the attractors.
In the local prediction of Eq.~\eqref{eq:profile_main} all members of a row of R share one modulus up to normalization, and hence one contrast, as long as their excitation away from R is negligible.
Rows of A can meet the decay and spacing tolerances by coincidence, because $2\Lambda_a=1.177$ lies next to $\Lambda_r=1.178$ at $b=3$, but their contrast falls along the row (Fig.~\ref{fig:combcontrast}).
The contrast therefore decides which row gives the decay rate and the spacing.
The direction of circulation does not depend on this choice in the rows checked at $b=3$ and $9$, because there the members of a row of A also wind in the direction of R on the half-level loop.
Inside its basin, at $b=9$, they wind in the direction of A.

\textit{Winding without a comb.} A weaker screen accepts the most localized pole with contrast above $3$ and a stable winding.
In a test guided by the mean-field targets it gives the classical sign for all $55$ candidates in four models.
Only $15$ of them agree with the classical frequency to within $15\%$ (\SMfig{fig:census}).
Two noncircular controls at $\aleph=3200$ show that the direction of circulation needs both the winding and the sign of $\Im(\lambda)$.
The focus-cycle pole $-1.516+1.359i$ winds $+1$ and the clockwise-control pole $-1.409+1.344i$ winds $-1$, at the same sign of $\Im(\lambda)$ (\SMfig{fig:winding}).
The mean-field cycle of the clockwise control has $\Lambda_r=1.418$ and $\Omega_r=-1.376$.
The screen also accepts locked flows, which have no repelling cycle: six locked controls, in which drive-locked fixed points have replaced R, support winding modes in this guided test, which is separate from the locked scan below.

\textit{Blind and locked scans.}\label{sec:blind}
In the blind scan the nesting is proposed from the Husimi ridges and the half level, and the direction of circulation from the winding screen, without the mean-field flow. The poles are searched in one frequency range that is the same for all points, so neither the screen nor the comb test uses $|\Omega_r|$ here.
Table~\ref{tab:blind} lists the outcomes.
No rotating case receives the opposite direction of circulation.
The four resolved combs are three counterclockwise cases and the mirror image of one of them.
They are three parameter points, and all their cycles co-rotate.
In the locked scan the comb test rejects all $17$ points to which the winding screen assigns an orbit.
The screen fails at one point that is not among these $20$, because it lies outside the uncorrected mean-field window: at $b=6.3$ and $\aleph=1600$, where the flow with the ordering correction is locked, it reports a counterclockwise orbit, opposite to the uncorrected mean-field cycle.
The comb test rejects this label.

\begin{table}[t]
\caption{Outcomes of the scans that use the winding screen, and of the comb test on the same points. Blind scan: ten flows ($\Ft=0$, $0.03$, $0.05$ and $0.08$ at $b=1$ and $9$, and the mirror images of the two at $\Ft=0.05$) at $\aleph=800$, $1600$ and $3200$. Locked scan: driven twin-cycle oscillator inside the locking window, $\aleph=800$--$6400$.}
\label{tab:blind}
\begin{ruledtabular}
\begin{tabular}{@{}lcc@{}}
 & Blind scan & Locked scan\\
\hline
Points & $30$ & $20$\\
Screen: correct nesting and direction & $21$ & \\
Screen: orbit where there is none & & $17$\\
Screen: opposite direction & $0$ & \\
Screen: abstains or incomplete & $9$ & $3$\\
Comb resolved & $4$ & $0$\\
\end{tabular}
\end{ruledtabular}
\end{table}

\section{Directions of circulation and flow classes}
\label{app:dictionary}\label{app:completeness}\label{app:dictionary_consequences}\label{app:dictionary_sense}\label{app:moves}

\begin{figure*}[t]
\centering
\includegraphics[width=\textwidth]{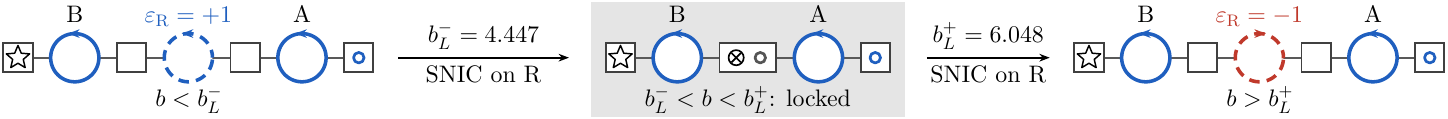}
\caption{\textit{Reversing the repelling cycle changes the decorated tree.}
Mean-field decorated trees of the driven twin-cycle oscillator ($\Ft=0.05$) below, inside, and above the locking window, read from the outside (left) to the inside (right), with one vertex per cycle (circles) and per region (boxes). Blue and red denote counterclockwise and clockwise circulation, and solid and dashed circles attraction and repulsion. Boxes hold the central source focus (blue circle), saddle ($\otimes$), source node (gray circle), and virtual source (\vsource), which stands for the point at infinity. The locked box is shorthand for the saddle and source node joined by the two arcs of the basin boundary [Fig.~\ref{fig:locking}(b)].}
\label{fig:trees}
\end{figure*}

This appendix proves the statements of Sec.~\ref{sec:lockwindow} on flow classes: the ordered directions of circulation fix the class, R cannot reverse without fixed points, and the Kerr resonator supports only co-rotating cycles.
It also follows the escape fundamental through a Hopf point, the control of Sec.~\ref{sec:orientation}.
Figure~\ref{fig:trees} shows the decorated trees of the three regimes of Fig.~\ref{fig:locking}, and \SMsec{app:graph_recipe} gives the graph construction.

\textit{Equivalence and tree.} Two flows are equivalent if a homeomorphism maps trajectories onto trajectories and preserves the direction of time, the orientation of the $(X,P)$ plane and the point at infinity, which we represent by a virtual source \vsource.
The cycles cut the plane into regions.
The decorated tree has one vertex per region and one per cycle, joined where a cycle bounds a region.
Each cycle carries its stability and its direction of circulation $\varepsilon=\pm1$, and each region its fixed points and separatrices.
A complete invariant also needs, in each region, the oriented embedding of the separatrices and the marks that match each boundary component to its cycle.
The equipped graphs of Ref.~\cite[Def.~6 and Theorem~1]{Kruglov2018} retain these data for the capped flow (\SMsec{app:dictionary_completeness}).
A reflection reverses all directions and keeps the products $\varepsilon_i\varepsilon_{i+1}$ of neighboring cycles.

\textit{Focus chirality.} For $\dot r=ar$ and $\dot\varphi=\omega$ with $a\ne0$, the orientation-preserving homeomorphism $(r,\varphi)\mapsto(r,\varphi-(\omega/a)\ln(r))$ turns spirals into the rays of a node and extends continuously across $r=0$.
The chirality of a focus is therefore physical information beyond the orbit-equivalence class, whereas the direction of circulation of a cycle belongs to it.
The resonator graphs of Refs.~\cite{Villa2025,Mutschler2026,Gomez2026} also carry such labels.
At a stable focus, the left excitation map of the focus mode with $\Im(\lambda)>0$ winds with the sign of this chirality, $\sgn(\omega)$ (\SMsec{app:hopf}).

\textit{Hopf control.} In a phase-rotation-symmetric model with $\gamma(x)=-8(x-x_r)(x-1)$ and $\Omega(x)=2-x/2$, we follow the escape fundamental of the repelling ring while $x_r$ decreases from $0.25$ through zero, where the ring shrinks onto the vacuum in a subcritical Hopf bifurcation and leaves an unstable focus.
The tracked pole stays within $0.18$, $0.047$ and $0.010$ of its local target at $\aleph=400$, $1600$ and $6400$, first $-\Lambda_r+i\omega_r$ and then the vacuum value.
Its left eigenoperator stays localized at the ring or the vacuum (weight above $0.95$), with $\Im(\lambda)>0$ throughout.
Because another pole comes within $0.10$, $0.029$ and $0.010$ near the Hopf point, the path is followed by continuity in $x_r$.
In the supercritical case the right phase-diffusion mode of the attracting ring continues from the focus eigenvalue in the same way.

\textit{One fixed point and $k$ cycles.}
Every cycle encloses a fixed point, since the field has index one along a cycle.
With a single fixed point the cycles are therefore nested, and the annuli between them contain no fixed point.
By the Poincar\'e-Bendixson theorem every trajectory in such an annulus runs from one cycle to the other, so the stabilities alternate.
The outermost cycle attracts because the flow points inward at infinity.
There are no saddles, and the only free labels are the directions of circulation.
For $k\ge1$, the ordered sequence $(k;\varepsilon_1,\ldots,\varepsilon_k)$ gives $2^k$ classes, or $2^{k-1}$ up to reflection.
For $k=0$ there is one class, with a sink and the source of the cap.
Outside the locking window the driven twin-cycle oscillator belongs to $(3;+,\varepsilon_{\rm R},+)$, with $\varepsilon_{\rm R}=+1$ below and $-1$ above the window.

\textit{A reversal needs fixed points.}
Take an annulus without fixed points between two closed curves that the flow crosses transversally, and define for its cycles
\begin{equation}
 q_{\rm ann}=\sum_{\rm attracting}\varepsilon_C-\sum_{\rm repelling}\varepsilon_C\,.
 \label{eq:annulus_charge}
\end{equation}
Choose nested closed curves that interpolate between the two boundaries, contain the cycles, and are crossed transversally everywhere else.
Such curves exist, because each hyperbolic cycle has a neighborhood foliated by transversal circles, and between two such neighborhoods every trajectory passes from one to the other (Poincar\'e-Bendixson), so the normalized time of flight interpolates between them.
Two choices can be deformed into each other, so the turn defined next does not depend on the choice.
Measured from the outward normal of these curves, the angle of $\bm f$ equals $\varepsilon_C\pi/2$ on a cycle $C$, and between two consecutive cycles it does not reach $\pm\pi/2$.
From the inner to the outer boundary the angle therefore advances by $\pi q_{\rm ann}$, up to the fixed deviations on the two boundaries.
This total turn is a homotopy invariant of drifts that have no zero in the annulus and keep the direction of crossing on the boundaries.
Hence $q_{\rm ann}$ cannot change while no fixed point enters.
Between A and B it equals $-\varepsilon_{\rm R}$, so a reversal of R changes it by two.
A fold of cycles removes two cycles of opposite stability and equal direction of circulation and leaves it unchanged.

\textit{Co-rotation in the Kerr resonator.}
The drift is tangent to a cycle $C$ that bounds a disk $\mathbb D$, so Green's theorem gives
\begin{equation}
 \int_{\mathbb D}\!\mathrm{div}\,\bm f\,\dd X\dd P=0\,,\quad
 \int_{\mathbb D}\!\mathrm{curl}\,\bm f\,\dd X\dd P=\varepsilon_C\int_0^T |\bm f|^2\dd t\,.
\end{equation}
For Eq.~\eqref{eq:flow}, $\mathrm{div}\,\bm f=2(x\gamma)'$ and $\mathrm{curl}\,\bm f=2(x\Omega)'$, and the drives contribute to neither.
If $\Omega-c\gamma=\Omega_0$ is constant for some $c$, then
\begin{equation}
 \varepsilon_C\int_0^T|\bm f|^2\dd t=2\Omega_0\,\mathrm{Area}(\mathbb D)\,,
 \label{eq:corotation}
\end{equation}
so all cycles have the direction of circulation $\sgn(\Omega_0)$ at any drive, and there is no cycle if $\Omega_0=0$.
The Kerr resonator with one-photon gain or loss and two-photon loss is of this kind, with $\Omega_0=\Delta+\Ut(\kappa_{1,-}-\kappa_{1,+})/(2\kt_{2,-})$ for $\Omega=\Delta-\Ut x$.
Opposite directions of circulation need a nonlinear relation between $\Omega$ and $\gamma$, which the twin-cycle oscillator has.

\section{Locking window at finite occupation}
\label{app:lockingdetails}

This appendix gives the data behind Secs.~\ref{sec:escapewinding} and \ref{sec:stationary}: where the comb is resolved and what happens inside the window.

\textit{Edges.} The deterministic edges $(4.447,6.048)$ move to $(4.539,6.478)$ at $\aleph=1600$ and $(4.492,6.243)$ at $3200$ when $\delta\gamma$ is included.
At each edge the period of R diverges as $|b-b_L^\pm|^{-1/2}$~\cite{Strogatz2024}: from $|b-b_L^\pm|=10^{-2}$ to $10^{-4}$ the product $T_r|b-b_L^\pm|^{1/2}$ changes by only $1\%$ at the lower and $6\%$ at the upper edge.
Near the edges the local expansion at finite period is not uniform.
Noise of strength $\aleph^{-1}$ masks the slow passage within $|b-b_L^\pm|\sim\aleph^{-2/3}$ of the edge, the scale of a noisy saddle-node bifurcation~\cite{Hathcock2021}.
\SMSec{app:classes} embeds this cut in the $(b,\Ft)$ class diagram.

\begin{figure}[t]
\centering
\includegraphics[width=0.94\columnwidth]{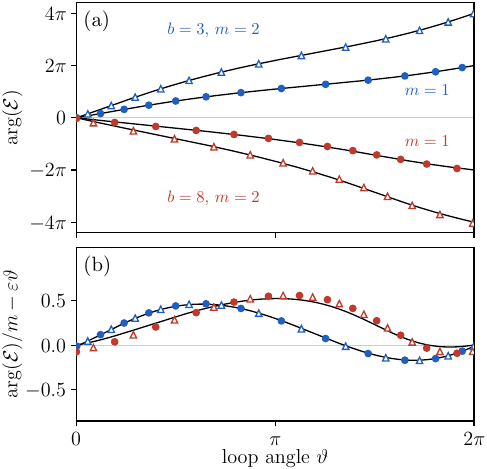}
\caption{\textit{The excitation phase of the escape harmonics follows the elapsed time on R and reverses with it.}
Driven twin-cycle oscillator at $\aleph=25600$, at $b=3$ (blue) and $b=8$ (red).
(a) Unwrapped excitation phase of the escape modes $m=1$ (circles) and $m=2$ (triangles) with $\Im(\lambda)>0$ along one counterclockwise circuit of the mean-field cycle R, against the polar angle $\vartheta$. Lines show the prediction $m\omega_rs$ of Eq.~\eqref{eq:profile_main}, with $s$ the elapsed time on R from the mean-field flow; one constant phase per mode is fitted.
(b) The same phases divided by $m$, relative to a uniform rotation $\varepsilon\vartheta$.}
\label{fig:harmonics}
\end{figure}

\textit{Where the comb is resolved.} Resolved combs have $w\,\sgn(\Im(\lambda))=+1$ below the window and $-1$ above it; at $\aleph=6400$ and $12800$ the ranges are sampled in steps of $0.25$ or less.
Below the window the comb test passes at $b=1$, $2$ and $3$ at $\aleph=3200$, where it fails at $3.6$ and $4$, at every sampled $b$ from $1$ to $4.4$ at $6400$ and $12800$, at $b=3$ and $4.4$ at $25600$, and at $b=3$ at $51200$.
Above the window it fails at every sampled $b$ from $6.2$ to $9$ at $\aleph=3200$ and from $6.1$ to $9.5$ at $6400$, apart from the comb at $b=9.25$ that we do not assign to R (see below); with the ordering correction, the points $b=6.2$ at $3200$ and $6.1$ at $6400$ lie inside the shifted window.
It passes at $7.75\le b\le9.5$ at $\aleph=12800$, where it fails at $6.25\le b\le7.5$; at $b=7.25$, $7.5$, $8$ and $8.5$ at $25600$, where it fails at $6.25$, $6.5$, $6.75$ and $7$; and at $b=6.75$, $7$, $7.25$ and $8$ at $51200$, where it fails at $6.5$.
At $\aleph=6400$ and $12800$ the comb test resolves a comb at every sampled $b$ from $1$ to $4.4$, just below the lower mean-field edge.
At $b=3$ a four-member comb already passes at $\aleph=3200$, with uneven spacings and decay rates up to $15\%$ below $\Lambda_r$, and from $6400$ on it settles onto the targets [Fig.~\ref{fig:matchedcombs}(b--d)].
At $\aleph=12800$ it has six members with windings $0$ to $+5$, the spacing $0.338$ to within $0.0002$, equal loop contrasts of $40$ and decay rates rising by $2.9\%$ along the row.
At $b=8$ no comb passes at $\aleph=6400$, and a three-member comb with mean spacing $14\%$ below $|\Omega_r|$ passes at $12800$.
This comb is marginal: at $\aleph=15222$ the test fails narrowly, because the larger spacing exceeds the smaller by $12\%$.
From $18102$ on, the test accepts a five-member comb at all five occupations computed.
Its mean spacing rises from $92\%$ of $|\Omega_r|$ at $18102$ to $98\%$ at $51200$ [Fig.~\ref{fig:matchedcombs}(f--h)].
At $25600$ its windings run from $0$ to $-4$, its spacings lie between $0.425$ and $0.435$, and its loop contrast is $62$ [Fig.~\ref{fig:matchedcombs}(g)].
The $j=2$ row of R appears at about twice the decay rate.
The overlap of the escape fundamental with Eq.~\eqref{eq:profile_main}, taken with the leading Gaussian layer, is $0.989$ at $b=3$, $\aleph=12800$, and at $\aleph=25600$ it is $0.995$ at $b=3$ and $0.984$ at $b=8$.
With the phase of the prediction reversed, these values fall to $0.46$, $0.46$ and $0.33$.
They do not vanish, because the modulus of the excitation varies along the orbit.
Along R the phases of the first two harmonics follow the elapsed time, and the deviation from uniform rotation is the same for both after division by $m$ (Fig.~\ref{fig:harmonics}).
The largest deviation from the elapsed-time phase is $0.005$ and $0.010$\,rad for $m=1$ and $2$ at $b=3$, and $0.076$ and $0.14$\,rad at $b=8$.
At the largest $\aleph$ of Fig.~\ref{fig:matchedcombs} both combs lie within $3\%$ of the local targets of R in decay rate and spacing.
Close to the lower edge the direction of circulation is resolved before the frequency: at $b=4.4$ the frequency of the $m=1$ member is $2.2$, $1.7$ and $1.4$ times $|\Omega_r|$ at $\aleph=6400$, $12800$ and $25600$, while its decay rate stays within $8\%$ of $\Lambda_r$.
The triplet accepted at $b=9.25$ and $\aleph=6400$ has an $m=1$ decay rate $22\%$ above $\Lambda_r$ and passes only for contrast factors above $1.27$, so we do not assign it to R.
From $\aleph=12800$ on, the decay rates of the accepted fundamentals above the window agree with $\Lambda_r$ to $6\%$ and the mean spacings with $|\Omega_r|$ to $14\%$.
At $\aleph=51200$ the combs at $b=6.75$, $7$ and $7.25$ pass for every contrast factor between $1.15$ and $1.7$, with mean spacings within $11\%$ of $|\Omega_r|$.
At $b=6.5$ the row with windings $0,-1,-2$ is present there, but its two spacings, $0.110$ and $0.159$, are still unequal.
The rejections above the window have different causes.
At $\aleph=3200$ no triplet meets the row and contrast conditions together, although several candidates have the classical sign.
For $6.5\le b\le7.5$ at $12800$ two competing families of loop-localized poles lie on either side of $\Lambda_r$.
The open circle of Fig.~\ref{fig:locking} marks, at $b=6.5$ and $\aleph=51200$, the $m=1$ member of one rejected triplet with windings $0,\sigma,2\sigma$ and loop contrasts above $10$, the one that minimizes the larger of its decay-rate ratio and its spacing ratio. At $b=6.25$ no such triplet exists at $\aleph=12800$ or $25600$.

\textit{Frequency shift at finite occupation.} In the twin-cycle oscillators the escape frequencies at finite $\aleph$ are shifted toward the direction of circulation of the attracting cycles.
The mean spacings of the combs that we assign to R exceed $|\Omega_r|$ below the window and lie $2\%$ to $14\%$ below it above the window.
In the undriven circular oscillator the escape fundamental of the charge-one block lies at $\Im(\lambda)\simeq\Omega_r+c/\aleph$ with $c>0$ for both directions of R.
For $0.05\le|\Omega_r|\le0.5$ the coefficient runs from $c\approx70$ to $140$ for a counterclockwise R and from $c\approx150$ to $220$ for a clockwise R.
The driven oscillator has a larger shift of the same sign: at $b=8$ the mean spacing lies $0.061$, $0.023$ and $0.011$ below $|\Omega_r|$ at $\aleph=12800$, $25600$ and $51200$, or $540$ to $790$ in units of $1/\aleph$.
Near the upper edge, where $|\Omega_r|$ is small, this compression toward zero frequency delays the comb to larger $\aleph$.
At $b=8$ the profile overlap of the best candidate with Eq.~\eqref{eq:profile_main} rises from $0.25$ at $\aleph=1600$ to $0.73$ at $6400$ and $0.978$ at $12800$, and of these three the comb test accepts only the last.
\SMSec{app:lockingdetails} lists the search settings and the poles.

\textit{Inside the window.} The half level remains closed [Fig.~\ref{fig:locking}(b)], and $|\lambda_1|$ and the phase-diffusion rates vary smoothly across both edges (Fig.~\ref{fig:lockingcontrols}).
At each of the $17$ sampled $b$ the trace distance to the stationary state at $b=3$ is smaller at $\aleph=3200$ than at $1600$, with maxima $0.085$ and $0.060$ (values in \SMsec{app:lockingdetails}).
At $\aleph=3200$ the slowest nonzero eigenvalue moves monotonically from $-9.3\times10^{-8}$ to $-1.3\times10^{-4}$ over these points.

\textit{Stationary state at the comb occupations.} At $\aleph=12800$ a direct sparse solve for the stationary state returns negative populations with a relative residual of $10^{-14}$, because $|\lambda_1|$ lies below the rounding level of the generator, a numerical floor of about $10^{-11}$, at every sampled $b$.
We therefore restrict the generator, truncated to coherences $|p\rangle\langle q|$ with $|p-q|$ up to a band width, to photon numbers $n\ge0.72\,\aleph$, a cut between the basin boundary near $x_r=0.45$ and the outer attracting cycle near $x=1$, and take its slowest right eigenvector by inverse iteration.
The restricted generator leaks only through the cut, at a rate below $10^{-12}$, and its next mode is the phase diffusion of the outer cycle, so the eigenvector, normalized to unit trace, is the quasi-stationary state of the outer basin. It is positive up to rounding, with no eigenvalue below $-3\times10^{-18}$.
Its trace distance to the same state at $b=3$ is $0.0118$ at $b=5.25$ and $0.026$ at $b=8$, equal within $1\%$ at $\aleph=3200$, $12800$, and $25600$, and it grows linearly in $|b-3|$, by $0.0052$ per unit of $b$ within $2\%$, at all $17$ sampled $b$ between $1$ and $9$ at $\aleph=3200$ and $12800$ and at all six at $25600$.
Moving the cut to $0.65\,\aleph$ or $0.8\,\aleph$, raising the band width from $16$ to $20$, or raising the photon-number cutoff leaves these distances unchanged to four digits.
The weight $P_{\rm in}$ at photon numbers $n<0.45\,\aleph$, from direct solves at $\aleph=1600$ and $3200$ where negative populations stay below $2\times10^{-11}$, falls from $0.090$ to $0.018$ at $b=3$ and from $0.0093$ to $1.2\times10^{-4}$ at $b=8$.
The rate $\phi(b)=\ln[P_{\rm in}(1600)/P_{\rm in}(3200)]/1600$ grows monotonically from $1.0\times10^{-3}$ at $b=3$ to $2.7\times10^{-3}$ at $b=8$ with no feature at either edge.
If the form $P_{\rm in}\propto\exp(-\aleph\phi)$ continues to $\aleph=12800$, the inner weight there is of order $10^{-6}$ at $b=3$ and smaller at larger sampled $b$.
This is an extrapolation from two occupations.
The phase-diffusion modes of A and B wind with $w\,\sgn(\Im(\lambda))=+1$ at all $40$ sampled $b$ around the two edges and at both $\aleph=3200$ and $6400$, inside the window as well.

\textit{Saddle and source node.} At the locked points the smaller Jacobian rate is at most $0.20$ (saddle) and $0.14$ (source node) of the larger.
At $b=5.9$ six real poles are localized on the loop (\SMfig{fig:lockedpoles}).
All lie within $0.042$ of the saddle targets $-\mu_u-n|\mu_s|$ with integer $n\ge0$, where $\mu_u>0>\mu_s$ are the rates of the saddle~\cite{Gaspard1995,Maier1997}.
Five of them also lie within $0.022$ of the source-node targets $-(n+1)\varkappa_1-\varkappa_2$, where $0<\varkappa_1\le\varkappa_2$ are the rates of the node.
Both ladders follow from the linearized flow with noise, whose adjoint modes are derivatives of a Gaussian along an expanding direction and polynomials along a contracting one.
With one exception the real poles therefore match both ladders, and they do not separate the saddle from the node reliably.

\textit{Scope.} The localization of the factors on a cycle, the half level of $p_{\rm B}$ with its offset $\mathcal C/\aleph$, the escape targets $-j\Lambda_r+im\omega_r$ and the rule for the direction of circulation are derived in the semiclassical limit and confirmed on identified poles; the comb test and the winding screen are empirical criteria.
Two points remain open: the real ladders of the saddle and of the source node on a locked boundary overlap, and at a SNIC it is not resolved whether the escape fundamental coalesces with its complex conjugate, mixes with other modes or loses its localization.
The construction fails where a repelling cycle approaches a saddle.
In the Kerr resonator of Ref.~\cite{Gomez2026}, close to the double homoclinic loop at which two repelling cycles merge, the conditions of App.~\ref{app:interfaces} fail at all $77$ tested points ($\aleph=8$--$30$), and no Liouvillian mode lies near a target of the repelling cycles (\SMsec{app:lockingdetails}).

\section{Readout of the direction of circulation}
\label{app:measurement}

This appendix gives the numbers behind Sec.~\ref{sec:dictionary}.

\textit{Stationary correlation.} In $\langle\hat a(t)\hat a(0)\rangle_{\rm ss}$, which the drive makes nonzero, mode $k\ge1$ has the residue $\Tr(\hat a\hat r_k)\Tr(\hat\ell_k^\dagger\hat a\hat\rho_{\rm ss})$, and $k=0$ gives the constant $\langle\hat a\rangle_{\rm ss}^2$.
Its modulus for the escape fundamental is $6\times10^{-5}$ at $b=2$ and $2\times10^{-4}$ at $b=3$, against $0.04$--$0.13$ for the phase-diffusion modes ($\aleph=3200$).

\textit{Modal amplitude.}
For the fit of the modal amplitude quoted in Sec.~\ref{sec:dictionary}, which identifies the pole in $95\%$ of synthetic records, the smallest budget tested, $30$ shots per preparation and delay, corresponds to $2\times10^4$ to $3.5\times10^4$ shots in total at $\aleph=200$.
The fraction is taken over $400$ synthetic records, with a standard error of about one percentage point, and the pole positions and the phase-rotation symmetry are supplied to the fit.
In the focus-cycle oscillator at $\aleph=200$, which lacks this symmetry and where the escape pole shares its frequency with other modes, the same fit amplifies noise by more than $10^{10}$ (\SMsec{app:measurement}).

\textit{Records near R.} For the driven twin-cycle oscillator we propagated $\int\dd^2\beta\,\pi^{-1}e^{im\theta}|\beta\rangle\langle\beta|$, restricted to $0.30<|\beta|^2/\aleph<0.65$ and with $\beta=|\beta|e^{i\theta}$, in the Heisenberg picture and evaluated it for $12$ coherent preparations on the half level.
This gives the heterodyne records of the shots that are still near R at a delay $t$.
We fitted $m=0$ and $m=1$ at seven delays in $1.5\le t\le4.5$ with one real pole and one complex-conjugate pair shared by all preparations, and read the winding from the fitted amplitudes, without mean-field input.
With $100$ shots per preparation and delay, $8400$ in total, the winding is $+1$ at $b=3$ in at least $99\%$ of $200$ synthetic data sets ($\aleph=3200$ and $12800$), and $-1$ at $b=8$ in $83\%$ ($\aleph=3200$) and in all of them ($\aleph=12800$).
The poles are not recovered: at $b=3$ and $\aleph=12800$ the noiseless fit gives $-0.76\pm0.84i$, far from the local target with $\Lambda_r=1.18$, and the result moves with the time window.
Inside the locking window, at $b=5.25$, the fit returns $+1$ in $45\%$ ($\aleph=3200$) and $74\%$ ($\aleph=12800$) of the data sets although R does not exist.

\textit{Two preparations.} For Fig.~\ref{fig:concept}, the half level crosses $P=0$ at $X=0.957$ and $X=-0.902$.
The excitation of the escape fundamental at the second point is $2.78$ times that at the first in modulus and is ahead by $183^\circ$ on the counterclockwise path between them.
The ratio of the two excitations is $-2.77-0.16i$.
The modulus ratio and the phase difference do not depend on the normalization of the mode or on the detected observable.
Along the whole half level the modulus stays above $0.21$ of its maximum and the phase advances by $2\pi$.

\textit{Drift.} The drift readout uses $\langle\alpha|\mathcal L^\dagger(\hat a)|\alpha\rangle$, evaluated exactly on $180$ rays, and the curve between A and B on which its radial part changes sign.
For the driven twin-cycle oscillator this drift has the form of Eq.~\eqref{eq:flow} with $G=0$ and the exact coefficients
\begin{align}
 \gamma_{\rm coh}(x)&=\gamma(x)+\frac{384}{5}\Bigl(\frac{x}{\aleph}+\frac1{\aleph^2}\Bigr)\,,\nonumber\\
 \Omega_{\rm coh}(x)&=\Omega_b(x)+\frac1\aleph\Bigl[b\bigl(3x-x_1-x_2\bigr)-\frac4{17}\Bigr]+\frac b{\aleph^2}\,,
 \label{eq:coherent_drift}
\end{align}
which follow from normal ordering and contain both the operator ordering and the smoothing by the coherent state.
At its largest radius R is tangent to a circle, so its radial drift vanishes there.
If the radial part changes sign once on each ray, this point lies on the curve, and the angular drift there has the direction of circulation of R.
If no fixed point lies between A and B, the angular drift has no zero on the curve and keeps this sign.
At $\aleph=3200$ and $12800$ it is positive on the whole curve at $b=3$ and $4.4$, changes sign at $b=5.25$ and $5.9$, and is negative at $b=6.5$, $7$ and $8$.
At $\aleph=800$ the points $b=6.5$ and $7$ read as locked, because the ordering correction and the smoothing by the coherent state, both of order $1/\aleph$, move the drift window to $(4.66,7.37)$.
Off the cut, above the saddle-node-loop point $(b,\Ft)=(6.861,0.0642)$, a clockwise R coexists with the locked saddle and source between the homoclinic loop and the fold (\SMsec{app:classes}).

\FloatBarrier

\bibliography{refs_LCtopo_v35}

\end{document}